\documentclass{IEEEtran}
\usepackage{cite}
\usepackage{amsmath,amssymb,amsfonts}
\usepackage{algorithmic}
\usepackage{graphicx}
\usepackage{textcomp}
\usepackage{physics}
\usepackage{siunitx}
\usepackage{bm}
\usepackage{esint}

\usepackage{xcolor}
\usepackage[caption=false,font=footnotesize]{subfig}
\usepackage{float}
\usepackage{url}
\usepackage{enumitem} 
\usepackage[frak=esstix]{mathalpha}
\AtBeginDocument{\RenewCommandCopy\qty\SI}
\def\BibTeX{{\rm B\kern-.05em{\sc i\kern-.025em b}\kern-.08em
    T\kern-.1667em\lower.7ex\hbox{E}\kern-.125emX}}
\usepackage{soul}
\usepackage[table]{xcolor}
\usepackage{hyperref}

\newcommand{\rvec}{\bm{r}}

\newcommand{\rfvec}{\bm{r}_\mathrm{f}}

\newcommand{\pvec}{\bm{p}}
\newcommand{\E}{\bm{E}}
 
\newcommand{\EAM}{E_\mathrm{AM}}
\newcommand{\xhat}{\hat{\bm{x}}}
\newcommand{\yhat}{\hat{\bm{y}}}
\newcommand{\zhat}{\hat{\bm{z}}}
\newcommand{\uhat}{\hat{\bm{u}}}

\newcommand{\dhat}{\hat{\bm{d}}}

\newcommand{\avg}[1]{\big< #1 \big>}
 
\newcommand{\Omegaf}{\Omega_\mathrm{f}}
\newcommand{\Omegab}{\Omega_\mathrm{b}}
\newcommand{\EAMpar}{\EAM^\parallel}
\newcommand{\EAMperp}{\EAM^\perp}
\newcommand{\EAMtot}{\EAM^\mathrm{tot}}
\newcommand{\ETI}{\E_\mathrm{TI}}
\newcommand{\Avg}[1]{\big< #1 \big>}
\newcommand{\Norm}[1]{\big|\big| #1 \big|\big|}

\newcommand{\Jscal}{\mathcal{J}_\text{s}}

\newcommand{\Jos}{\mathcal{J}_\text{os}}

\newcommand{\Itot}{I_\mathrm{tot}}
\newcommand{\Ipar}{I_\parallel}
\newcommand{\Iperp}{I_\perp}

\newcommand{\Ruhat}{R^{\uhat}_{\parallel}}
\newcommand{\Rdhat}{R^{\dhat}_{\parallel}}

\newcommand{\Vfoc}{\mathcal{V}_{50\%}}
\newcommand{\SAR}{\mathrm{SAR}_\mathrm{10g}}

\begin{document}
\title{Orientation-Selective Microwave Temporal Interference Fields for Noninvasive Deep Brain Stimulation}
\author{Mika Söderström and Mariana Dalarsson

\thanks{M. S. and M. D. are with the Department of Electromagnetics and Plasma Physics, KTH Royal Institute of Technology, 100 44 Stockholm, Sweden \\(e-mail: \href{mikaso@kth.se}{mikaso@kth.se}).}}

\maketitle

\begin{abstract}
Microwave temporal interference (TI) has been demonstrated as a method for noninvasive deep brain stimulation. Existing TI formulations, however, rely on scalar envelope metrics that neglect the orientational dependence of neuronal activation.
In this work, we present an orientation-selective extension of microwave TI. The proposed framework introduces orientation-selective envelope formulations together with an orientation-selective TI optimization. The resulting field-shaping framework enables simultaneous control of the spatial localization and dominant orientation of the generated envelope field.
Numerical simulations in a realistic anatomical head model demonstrate that spatially localized envelope fields can be aligned with prescribed target directions. High alignment ratios were obtained for all investigated directions, while maintaining focality values comparable to or better than those achieved using scalar envelope optimization. The proposed framework extends microwave TI from conventional spatial envelope shaping to joint spatial and orientational envelope shaping, enabling envelope orientation to be both quantified and controlled, providing an additional degree of selectivity for future neuromodulation applications.

\end{abstract}


{
  \renewcommand{\thefootnote}{}%
}
 
%
\IEEEpeerreviewmaketitle

\section{Introduction}
\IEEEPARstart{D}{eep} brain stimulation (DBS) is a neuromodulation technique used to modulate neuronal activity in targeted deep brain regions~\cite{Harmsen2020}, traditionally achieved using surgically implanted electrodes~\cite{Krauss2020}. This method is used to treat neurological diseases such as Parkinson's disease, epilepsy, and depression~\cite{Lozano2019, Salanova2018, Wu2021}. Although DBS has demonstrated clinical efficacy, its invasive nature and associated risks motivate the development of noninvasive alternatives~\cite{Krauss2020}. 

Noninvasive DBS however faces fundamental challenges in achieving sufficient penetration depth, while maintaining field focality, selectivity, and effectively engaging neuronal stimulation mechanisms. Temporal interference (TI) stimulation has recently emerged as a promising approach for achieving neuromodulation using externally applied fields~\cite{Grossman2017}. Temporal interference is a noninvasive neuromodulation technique that exploits the frequency-dependent low-pass filtering properties of neurons~\cite{Hutcheon2000}. By superposing two high-frequency electromagnetic fields, differing slightly in frequency, a low-frequency amplitude-modulated envelope is generated that can stimulate neural tissue, while the individual high-frequency fields do not~\cite{Grossman2017}. This enables the fields to pass through superficial brain regions without inducing neuronal stimulation, thereby reducing unintended activation and improving spatial focus compared to noninvasive low-frequency stimulation~\cite{Gunduz2020}.

High-frequency TI studies rely on a scalar envelope formulation that only captures the envelope amplitude~\cite{Ahsan2022}. However, neuronal activation is known to depend strongly on field orientation, where electric fields aligned with neuronal axons can produce substantially stronger activation than fields oriented orthogonally~\cite{Lehto2017}. 
In patient-specific models of the subthalamic nucleus (STN), it has been demonstrated that orientation-selective stimulation can increase activation of the hyperdirect pathway, which is believed to contribute to therapeutic benefit in Parkinson's disease, while reducing activation of nearby internal capsule fibers that are associated with stimulation-induced side effects~\cite{Slopsema2018}. Notably, the dominant orientations of these pathways are approximately orthogonal within the stimulated region. The same study further proposed that orientation-selective stimulation may be relevant when multiple neural pathways intersect or occupy the same anatomical region while exhibiting different trajectories. Examples include DBS of the globus pallidus internus (GPi) for Parkinson's disease, thalamic targets for essential tremor, and white matter targets for treatment-resistant depression, where pathways of therapeutic interest may run in different directions or cross one another~\cite{Slopsema2018}. 
These observations suggest that field orientation may provide an additional degree of selectivity beyond spatial targeting alone. 

The same principle is applicable to noninvasive TI stimulation, where two envelopes with identical scalar amplitudes can exhibit substantially different directional characteristics and therefore interact differently with the underlying neural structures. Consequently, optimization based solely on envelope magnitude neglects potentially important information contained in the orientation of the generated field. Effective TI stimulation may therefore benefit from control not only of the spatial distribution of the envelope field, but also of its orientation relative to the targeted neuronal pathways. The concept of orientation-selective field steering has previously been demonstrated through the superposition of field distributions with different dominant orientations~\cite{Xue2025}. However, orientation was treated primarily as an observed property of the resulting fields rather than as a quantity to be explicitly optimized or quantified, providing neither explicit control nor quantitative evaluation of orientational selectivity.

In this work, an orientation-selective extension of microwave temporal interference is introduced to enable explicit control and evaluation of envelope orientation. 
Building on the framework developed by the present authors on scalar microwave TI in~\cite{Soderstrom2026} and initial formulation of orientation-selective microwave TI in~\cite{Soderstrom2026URSI}, the approach in this paper extends conventional envelope field optimization by explicitly incorporating a prescribed field orientation into both the envelope formulation and the optimization process. By promoting envelope modulation along a desired direction while suppressing orthogonal and background components, the method aims to achieve both spatial and orientational selectivity. Its performance is evaluated numerically at the electromagnetic field level using a realistic anatomical head model, with the objective of generating envelope fields that are not only spatially localized but also preferentially aligned with a specified direction. The proposed framework thereby establishes a foundation for orientation-selective microwave TI, enabling more selective approaches to noninvasive neuromodulation systems.

\section{Theory and Methodology}
\begin{figure*}[!t]
    \centering
    \includegraphics[width=0.85\linewidth]{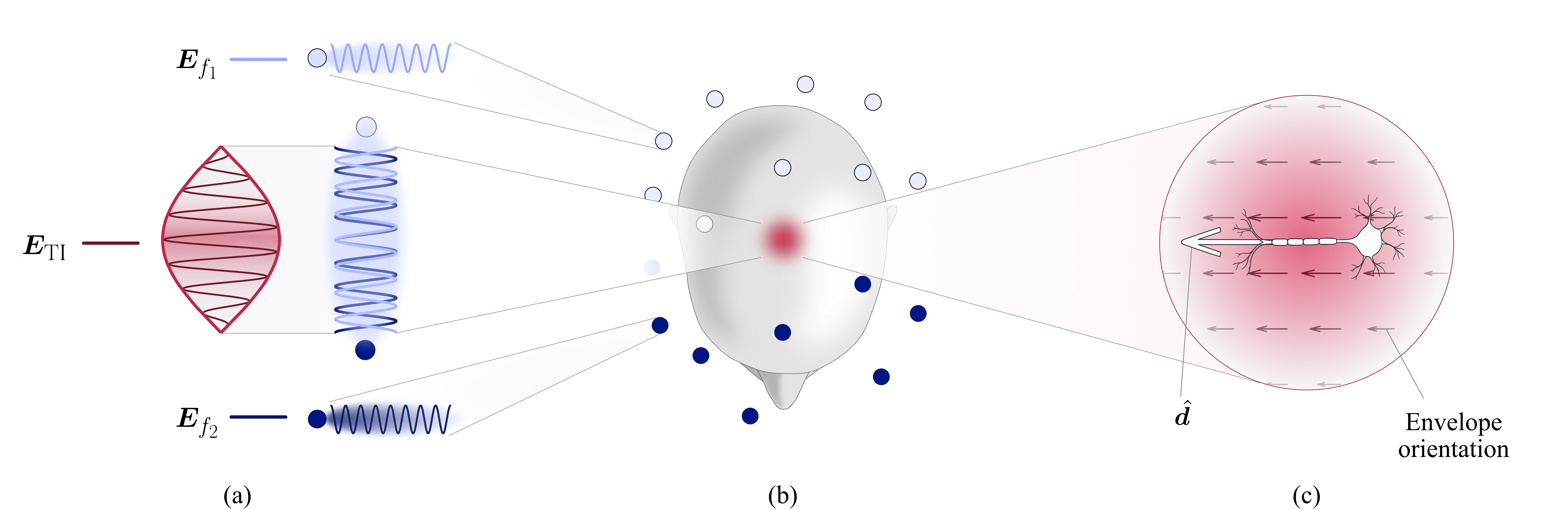}
    \caption{Conceptual illustration of orientation-selective TI stimulation. (a) Antenna elements (dots) generate two high-frequency fields $\E_{f_1}$ and $\E_{f_2}$ (light and dark blue) that interfere to produce a TI field $\ETI=\E_{f_1}+\E_{f_2}$ (red) with a low-frequency envelope. (b) The elements are arranged around the head such that the interference occurs at a deep brain target region. (c) In the target region, the envelope field should be aligned with the desired direction $\dhat$ to obtain orientation-selectivity as well as spatial focusing.}
    \label{fig:method}
\end{figure*}

An overview of orientation-selective microwave temporal interference is presented in Fig. \ref{fig:method}. An external antenna array generates two high-frequency electric fields, $\E_{f_1}$ and $\E_{f_2}$, that interfere within a deep brain target region to produce a low-frequency amplitude-modulated envelope field. The objective is to shape this envelope such that it is both spatially localized around the target location and preferentially aligned with a prescribed direction $\dhat$, corresponding to the desired neuronal orientation. 

Building upon the microwave TI framework presented in \cite{Soderstrom2026}, this section first reviews the conventional scalar TI formulation and introduces orientation-selective envelope formulations. Subsequently, an orientation-selective optimization framework is presented, consisting of a time-reversal (TR) stage for carrier field generation with a dominant direction followed by a TI optimization stage for orientational envelope formation, to achieve both spatial and orientational selectivity. Finally, the evaluation metrics and numerical implementation used to assess the proposed field-shaping method are described.

\subsection{Fundamentals of Microwave Temporal Interference}
Temporal interference stimulation is based on the superposition of two high-frequency electric fields with closely spaced carrier frequencies. Although neurons are not expected to directly respond to the individual carrier fields, their interaction gives rise to a low-frequency amplitude-modulated envelope oscillating at the difference frequency $\Delta f$, which has been proposed as the relevant quantity for neural modulation \cite{Grossman2017}. 

At the electromagnetic field level, the total TI field is given by 
\begin{equation} 
\ETI(\rvec) = \E_{f_1}(\rvec) + \E_{f_2}(\rvec), 
\end{equation} 
where $\E_{f_1}$ and $\E_{f_2}$ denote the electric fields generated at frequencies $f_1$ and $f_2=f_1+\Delta f$, respectively.

Following the scalar TI envelope formulation of \cite{Grossman2017}, as employed for microwave TI in \cite{Soderstrom2026}, the amplitude-modulated envelope magnitude is expressed as
\begin{equation} 
    \EAM(\rvec) = 2\min \left( \Norm{\E_{f_1}(\rvec)}, \Norm{\E_{f_2}(\rvec)} \right)
    \label{eq:EAM} 
\end{equation} 
where $\Norm{\cdot}$ denotes the Euclidean norm. This scalar envelope formulation provides a measure of the achievable modulation depth independent of field orientation and has been widely adopted in previous TI studies.

\subsection{Orientation-Selective Envelope Formulation}
\label{sec:methods_envelope_formulation}
Neural activation is known to depend strongly on the orientation of the electric field relative to the underlying neuronal structures, where electric fields aligned with neuronal axons can produce substantially stronger activation than fields oriented orthogonally \cite{Lehto2017}. The scalar envelope formulation in Eq.~\eqref{eq:EAM}, however, depends only on the magnitudes of the carrier fields and treats all field directions equivalently. Two envelope fields with identical scalar amplitudes and spatial distributions may therefore differ in the orientation of their underlying field components. Since the scalar formulation does not contain any information about field orientation, it provides no means of describing or controlling envelope modulation along a prescribed direction. An alternative formulation is therefore introduced to explicitly account for the orientation of the envelope field.

To account for the orientation dependence, the scalar envelope formulation is extended by projecting the electric fields onto a specified desired unit direction vector $\dhat(\rvec)$. The direction vector may be spatially invariant or vary with position to represent the local axonal orientation. The resulting parallel envelope, i.e. the magnitude of the envelope component parallel to the specified orientation $\dhat$, is defined as
\begin{equation}
    \EAMpar = 2 \min\big(\big|\dhat \cdot \E_{f_1}\big|, \big|\dhat\cdot \E_{f_2}\big|\big)
    \label{eq:EAM_par}
\end{equation}
which may be interpreted as an orientation-selective extension of the scalar envelope formulation in Eq.~\eqref{eq:EAM}.

Similarly, the perpendicular envelope, i.e. the magnitude of the envelope perpendicular to $\dhat$, can be defined as
\begin{equation}
    \EAMperp = 2 \min\big(||\dhat \times \E_{f_1}||, ||\dhat \times \E_{f_2}||\big).
    \label{eq:EAM_perp}
\end{equation}
and quantifies the modulation depth associated with field components orthogonal to the desired direction.

For clarity, the scalar envelope in Eq.~\eqref{eq:EAM} is hereafter denoted as the total envelope amplitude, 
\begin{equation} 
    \EAM(\rvec) = \EAMtot(\rvec) = 2\min \left( \Norm{\E_{f_1}(\rvec)}, \Norm{\E_{f_2}(\rvec)} \right)
    \label{eq:EAM_tot} 
\end{equation} 
which represents the conventional scalar TI envelope measure and is independent of the field orientation. 
It may be interpreted as an orientation-independent upper bound on the achievable envelope modulation at a given location, becoming exact only when the two carrier fields are locally aligned.

Because the TI envelope operation is nonlinear, the quantities $\EAMtot$, $\EAMpar$, and $\EAMperp$ do not constitute an additive decomposition of a common envelope field. Rather, they represent complementary envelope measures obtained from the total, parallel, and perpendicular carrier-field components, respectively. Together, the envelope formulations in Eqs.~\eqref{eq:EAM_par}--\eqref{eq:EAM_tot} enable the transition from conventional scalar envelope optimization to the orientation-selective field-shaping framework proposed in this work.

\subsection{Orientation-Selective Optimization}
\label{sec:methods_optimization}
The goal of the proposed framework is to realize a TI envelope that is both spatially localized and preferentially aligned with a prescribed direction $\dhat$ within a target region $\Omegaf$. Ideally, the generated envelope field should be dominated by components aligned with the prescribed direction $\dhat$, with minimal envelope in orthogonal directions.

Achieving this requires control over both the spatial distribution and orientational characteristics of the generated electromagnetic fields. To this end, a two-stage optimization framework is employed, following the general structure introduced in \cite{Soderstrom2026}. First, an orientation-informed time-reversal stage is used to generate electric fields with the desired field orientation at the target location while simultaneously promoting spatial localization of the field distribution. Subsequently, an orientation-selective TI optimization is performed to maximize the envelope component aligned with the desired direction while suppressing unwanted envelope modulation. 

The two stages serve complementary purposes. The time-reversal stage promotes orientational electric-field generation, whereas the TI stage promotes orientational envelope formation. Together, they enable simultaneous spatial and orientational selectivity of the generated TI envelope.

\subsubsection{Orientation-Informed Time-Reversal}
\label{sec:method_TR}
Electromagnetic time-reversal is a well-established method for focusing EM fields in biological tissue \cite{Zanoli2021}. In TR, a virtual source is placed at the desired focal location, and the resulting fields are recorded at candidate antenna positions. These recorded responses are then time-reversed and re-transmitted, leading to constructive interference and field focusing at the original source location \cite{deRosny2008}. 

In \cite{Soderstrom2026}, the iterative time-reversal framework was employed to determine the optimal placement and orientation of the sources. The virtual source was constructed from three orthogonal electric point dipoles, producing an approximately isotropic source containing all Cartesian field components. The relative contributions of the three dipoles were iteratively refined to compensate for the heterogeneous and lossy properties of the head and to better approximate an isotropic focal field.

In contrast, in the present work, a preferred field orientation is prescribed through the desired direction $\dhat$. Consequently, an isotropic virtual source containing all three Cartesian field components is no longer required. Instead, the virtual source is represented by a single electric point dipole with polarization $ \pvec \parallel \dhat$. 
Since only a single dipole component is considered, no balancing of Cartesian field components is required, and the iterative refinement used in \cite{Soderstrom2026} can be omitted. 

The orientation-informed TR stage thus provides a spatially focused field distribution with a prescribed dominant field orientation, forming the basis for the orientation-selective TI optimization described in the following subsection.

\subsubsection{Orientation-Selective Temporal Interference Optimization}
\label{sec:method_TI}
Following the TR stage, the amplitudes, phases, and frequency assignments of the array elements are optimized to shape the resulting TI envelope. For reference, the scalar TI optimization objective used in \cite{Soderstrom2026} is given by 
\begin{equation}
    \Jscal = \frac{\avg{\EAMtot(\rvec)}_{\Omegab}}{\avg{\EAMtot(\rvec)}_{\Omegaf}} 
    \label{eq:objective_TI_scalar}
\end{equation}
where $\Omegaf$ denotes the focal region, $\Omegab$ denotes the background region, and $\Avg{\cdot}_{\Omega}$ denotes the spatial average over the region $\Omega$. Minimizing \eqref{eq:objective_TI_scalar} promotes strong envelope modulation within the focal region while suppressing envelope modulation elsewhere.

To incorporate orientation selectivity, the scalar objective is extended to account for both the parallel and perpendicular envelope components introduced in Section~\ref{sec:methods_envelope_formulation}. The proposed orientation-selective objective function is defined as
\begin{equation} 
    \Jos = 
    w_1 \frac{ \Avg{\EAMpar}_{\Omegab} }{ \Avg{\EAMpar}_{\Omegaf} } 
    + w_2 \frac{ \Avg{\EAMperp}_{\Omegaf} }{ \Avg{\EAMpar}_{\Omegaf} } 
    + w_3 \frac{ \Avg{\EAMtot}_{\Omegab} }{ \Avg{\EAMpar}_{\Omegaf} } 
    \label{eq:objective_TI_dir} 
\end{equation}

where $w_1$, $w_2$, and $w_3$ are weighting factors. The first term promotes strong envelope modulation aligned with the prescribed direction $\dhat$ within the focal region while suppressing parallel envelope modulation in the background. The second term penalizes envelope components orthogonal to $\dhat$ within the focal region, thereby discouraging mixed-polarization solutions and promoting an orientation-selective field distribution. The third term suppresses overall envelope modulation in the background region to further improve spatial confinement. 

Consequently, the optimization seeks envelope distributions that simultaneously exhibit strong modulation along the desired direction, minimal modulation in orthogonal directions, and high spatial selectivity. The weighting factors may be adjusted to accommodate different target orientations, array geometries, and desired trade-offs between orientation selectivity and spatial confinement.

\subsection{Evaluation Metrics}
\label{sec:method_metrics}

\subsubsection{Envelope Alignment Ratio}
To quantify how well the envelope field is aligned with the desired direction $\dhat$, we define the parallel envelope alignment ratio as
\begin{equation}
    \Rdhat = \frac{\Avg{\EAMpar(\dhat)}_{\Omegaf}}{\Avg{\EAMtot}_{\Omegaf}}
\end{equation}
The parallel envelope ratio represents the mean envelope intensity aligned with the desired direction $\dhat$, normalized by the mean total envelope intensity within the focal region $\Omegaf$. Consequently, $0 \le R_{\parallel}^{\dhat} \le 1$, where values approaching 0 indicate negligible envelope modulation aligned with $\dhat$, while values approaching 1 indicate a highly aligned envelope field within the focal region.

The parallel envelope alignment ratio can be generalized to an arbitrary unit vector $\uhat(\theta,\varphi)$ as
\begin{equation}
    \Ruhat = \frac{\Avg{\EAMpar(\uhat(\theta,\varphi))}_{\Omegaf}}{\Avg{\EAMtot}_{\Omegaf}} 
    \label{eq:Ruhat}
\end{equation}
By varying the polar and azimuthal angles $(\theta,\varphi)$, the angular dependence of the envelope alignment can be characterized.

\subsubsection{Envelope Field Intensity}
To quantify the strength of the generated envelope fields, we evaluate the peak total, parallel, and perpendicular envelope intensities within the focal region $\Omegaf$. The peak total envelope intensity is defined as
\begin{equation}
    \Itot = \max_{\rvec\in \Omegaf}\EAMtot(\rvec)
\end{equation}
which corresponds to the intensity metric used in \cite{Soderstrom2026}.

To assess the strength of the envelope aligned with the desired direction $\dhat$, we further define the peak parallel envelope intensity as
\begin{equation}
    \Ipar = \max_{\rvec\in \Omegaf} \EAMpar(\dhat,\rvec)
\end{equation}
and the peak perpendicular envelope intensity as
\begin{equation}
     \Iperp = \max_{\rvec\in \Omegaf} \EAMperp(\dhat,\rvec)
\end{equation}
The quantities $\Itot$, $\Ipar$, and $\Iperp$ characterize the maximum achievable envelope strength of the total, desired, and undesired field components, respectively. Since the maxima are determined independently, they may occur at different spatial locations within the focal region. Consequently, $\Ipar$ and $\Iperp$ do not generally sum to $\Itot$.

\subsubsection{Focality}
To quantify the spatial confinement of the total envelope field, we evaluate the focality metric $F$ introduced in \cite{Soderstrom2026}. The focality volume, denoted $\Vfoc$, is defined as the connected set of neural-tissue voxels containing the target location $\rfvec$ for which the total envelope field exceeds 50\% of its maximum value, i.e., 
\begin{equation} 
    \EAMtot(\rvec) \geq 0.5\,\Itot. 
    \label{eq:focality_volume}
\end{equation}
The physical volume occupied by this connected region is denoted $V_{50\%}$. The focality is then defined as \begin{equation} 
    F = V_{50\%}^{1/3}. 
    \label{eq:focality}
\end{equation} 
The metric $F$ has units of meters and can be interpreted as an effective linear dimension of the focal region. Since it is defined from the total envelope field $\EAMtot$, the focality is independent of the desired direction $\dhat$. It therefore serves as an orientation-independent reference metric for evaluating spatial confinement. Smaller values of $F$ correspond to more spatially confined envelope fields, whereas larger values indicate a more spatially extended focal region.

\subsection{Specific Absorption Rate}
\label{sec:method SAR}
Safety compliance is assessed using the specific absorption rate (SAR) according to the IEEE guidelines for electromagnetic exposure assessment \cite{IEEE_safety}. The local SAR is given by
\begin{equation}
    \mathrm{SAR}(\rvec) = \frac{\sigma(\rvec) ||\E(\rvec)||^2}{2 \rho(\rvec)},
    \label{eq:SAR}
\end{equation}
where $ ||\E(\rvec)||^2$ denotes the peak electric-field magnitude, $\sigma$ the electrical conductivity, and $\rho$ the tissue density. 

For TI excitation, the SAR contribution from each driving frequency is computed independently and subsequently summed to obtain the total SAR exposure, consistent with IEEE multi-frequency exposure standards \cite{IEEE_safety}. 

To provide a common exposure reference for comparing the resulting field distributions, the source excitations are scaled such that the peak 10-g averaged SAR, denoted  $\SAR$, does not exceed 10~W/kg. This value corresponds to the IEEE local exposure limit for the head and torso in restricted environments and is intended to provide a conservative bound on thermally induced tissue heating during prolonged exposures \cite{IEEE_safety}. 

In the present work, the SAR constraint is used as a standardized electromagnetic exposure reference for normalizing and comparing the resulting orientation-selective field distributions. However, compliance with this limit alone does not establish clinical safety or stimulation efficacy.

\subsection{Numerical Implementation}
Unless otherwise stated, all aspects of the numerical model, source arrangement, and optimization implementation are identical to those reported in \cite{Soderstrom2026}. The principal methodological differences are the orientation-informed time-reversal formulation presented in Section \ref{sec:method_TR} and the orientation-selective optimization objective presented in Section \ref{sec:method_TI}.

\subsubsection{Numerical model}
Numerical simulations were performed in COMSOL Multiphysics \cite{COMSOL_v63} using a frequency-domain formulation. Electromagnetic fields were generated using an array of 32 magnetic point dipoles (MPDs) surrounding a heterogeneous anatomical head model. The MPDs are idealized sources with independently controllable position, orientation, magnitude, and phase. Unlike practical antennas, the MPDs are not associated with a specific radiating geometry and therefore do not exhibit mutual coupling effects. Their use enables the field-shaping capabilities of the proposed optimization framework to be studied independently of antenna-design considerations.

The anatomical model corresponds to the Duke head model from the Virtual Population \cite{gosselin2014virtual}. Tissue dielectric properties and densities were obtained from the IT'IS tissue database \cite{ITISTissueDatabase}. The numerical setup, boundary conditions, and candidate source arrangement are identical to those used in \cite{Soderstrom2026}, to which the reader is referred for additional details.

\subsubsection{Excitation Frequencies}
The carrier frequencies were chosen as $f_1 = 915~\mathrm{MHz}$ and $ f_2 = f_1 + 100~\mathrm{Hz} $ resulting in an envelope frequency of $\Delta f = 100~\mathrm{Hz}$. The carrier frequency of 915~MHz was selected within the range evaluated in~\cite{Soderstrom2026}. 
The envelope frequency was selected to fall within the range commonly associated with neural modulation by TI stimulation \cite{Acerbo2022,Botzanowski2025}.

\subsubsection{TI Optimization Setup}
The TI optimization problem was solved using the same genetic-algorithm framework and optimization variables as described and used in \cite{Soderstrom2026}. The only modification relative to the previous work is the objective function defined in Eq.~(\ref{eq:objective_TI_dir}). Sensitivity analyses using seven different weight combinations for each considered optimization direction (results omitted for brevity) showed that the resulting solutions were relatively insensitive to moderate variations in the weighting factors. Equal weighting factors of $w_1=w_2=w_3=1$ were therefore used throughout the study. This choice provides a balanced trade-off between parallel-envelope enhancement, perpendicular-envelope suppression, and spatial confinement.

As in \cite{Soderstrom2026}, the focal region $\Omegaf$ serves as a numerical support region within the optimization objective rather than representing a specific anatomical structure or therapeutic volume. Since the present work is concerned with orientation-selective field shaping rather than modeling neural activation, a simple spherical support region is adopted. The focal region is therefore defined as a sphere of radius 1~cm centered at the target location $\rfvec$, while the background region $\Omegab$ consists of all remaining voxels in the head model. This formulation promotes highly localized envelope fields around the target location without assuming a particular stimulation volume or neural response.

\section{Results}
The proposed orientation-selective microwave TI framework was evaluated in terms of its ability to generate envelope fields with prescribed orientations while maintaining spatial localization. Specifically, three independent optimizations were performed for the target directions $\dhat \in \{\xhat,\yhat,\zhat\}$, corresponding to the left-right, anterior-posterior, and inferior-superior directions of the head-centered coordinate system, respectively. These three Cartesian directions were selected to demonstrate orientation-selective field shaping along three mutually orthogonal directions.

For each direction, the complete optimization framework described in Section~\ref{sec:methods_optimization} was executed independently. Consequently, each direction yields a unique antenna array configuration, including distinct source locations, frequency assignments, orientations of the magnetic dipole moments, amplitudes, and phases. Throughout this section, the $\xhat$-, $\yhat$-, and $\zhat$-optimized solutions therefore refer to three separately optimized arrays.

The results are presented in terms of spatial envelope field distributions, quantitative performance metrics, and angular dependency of the orientation selectivity. All reported field magnitudes are normalized according to the SAR constraint described in Section~\ref{sec:method SAR}.

\subsection{Spatial Envelope Fields}
\begin{figure*}[!t] 
\centering 
    \subfloat[]{ 
        \begin{minipage}{0.31\textwidth} 
        \centering 
        \includegraphics[width=0.8\linewidth]{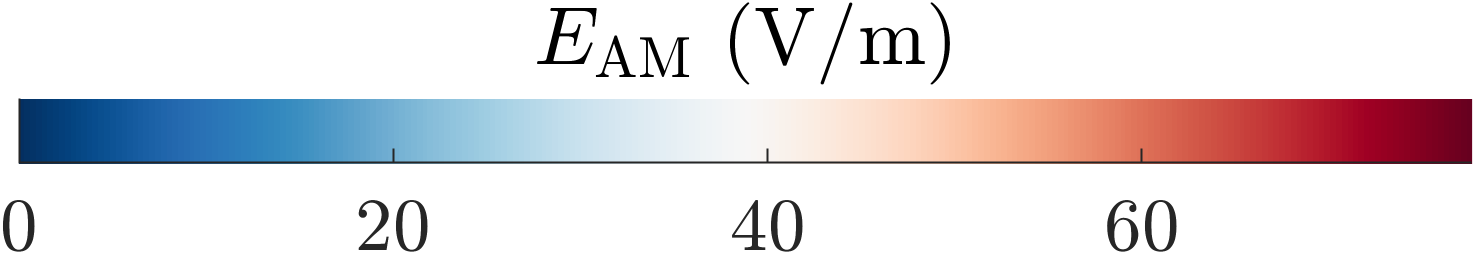}
        \\\vspace{5pt}
        \includegraphics[width=0.35\linewidth]{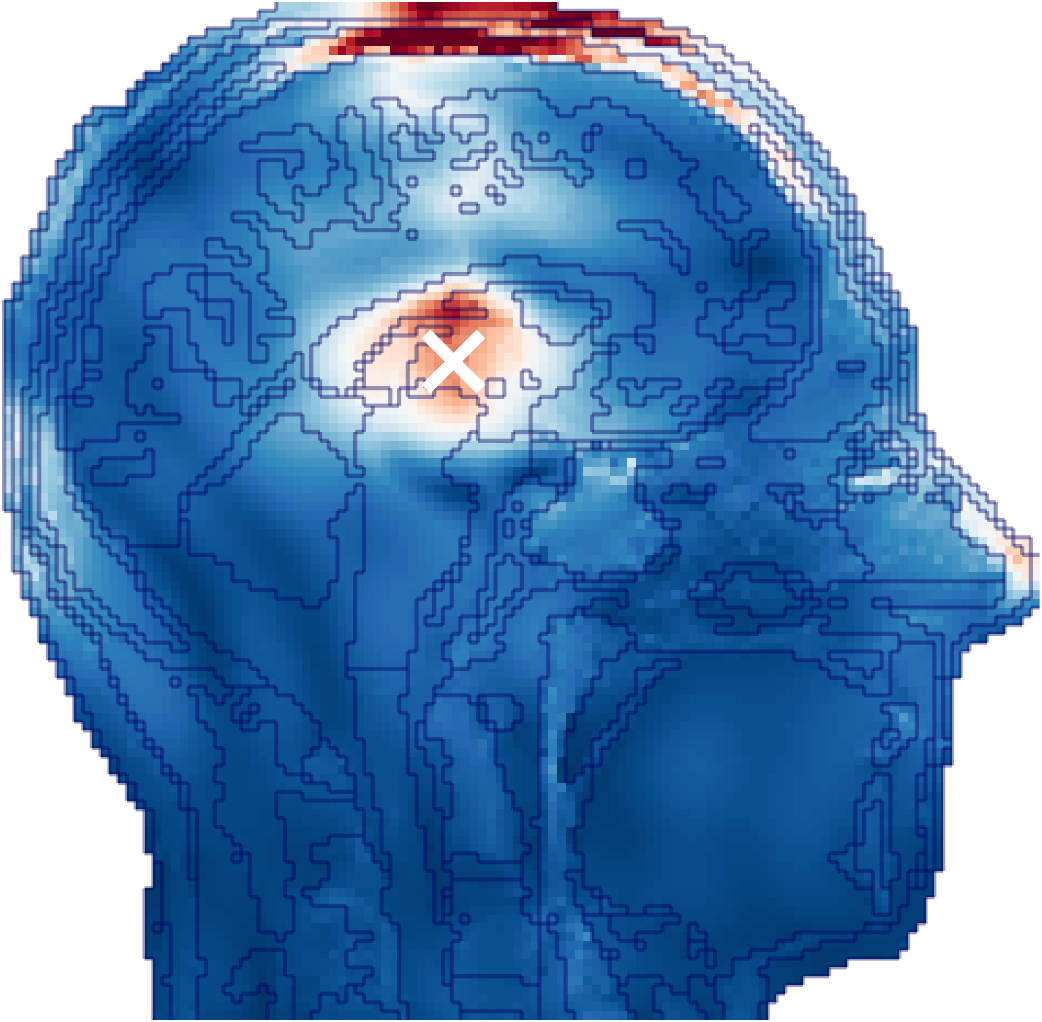}
        \hfil
        \includegraphics[width=0.25\linewidth]{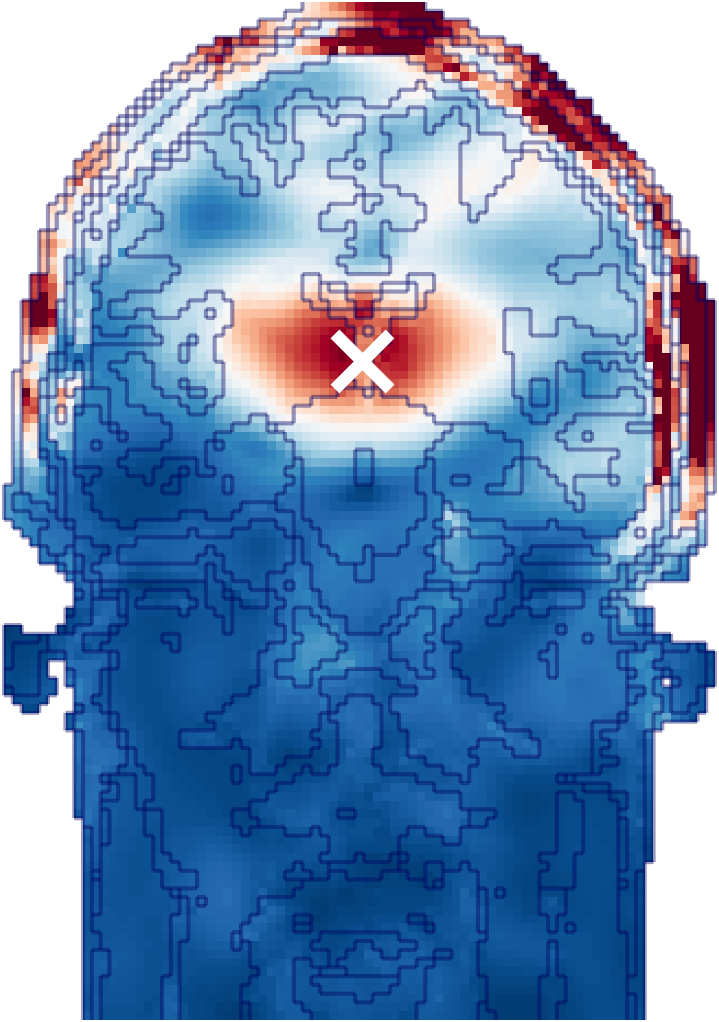} 
        \hfil
        \includegraphics[width=0.25\linewidth]{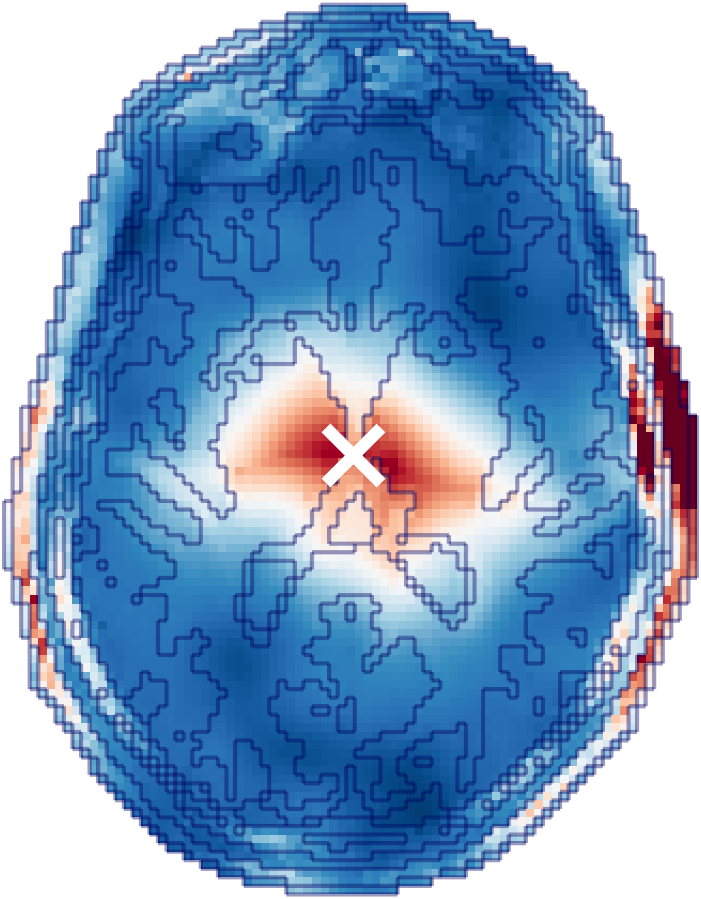} 
        \\\vspace{5pt}
        \includegraphics[width=0.35\linewidth]{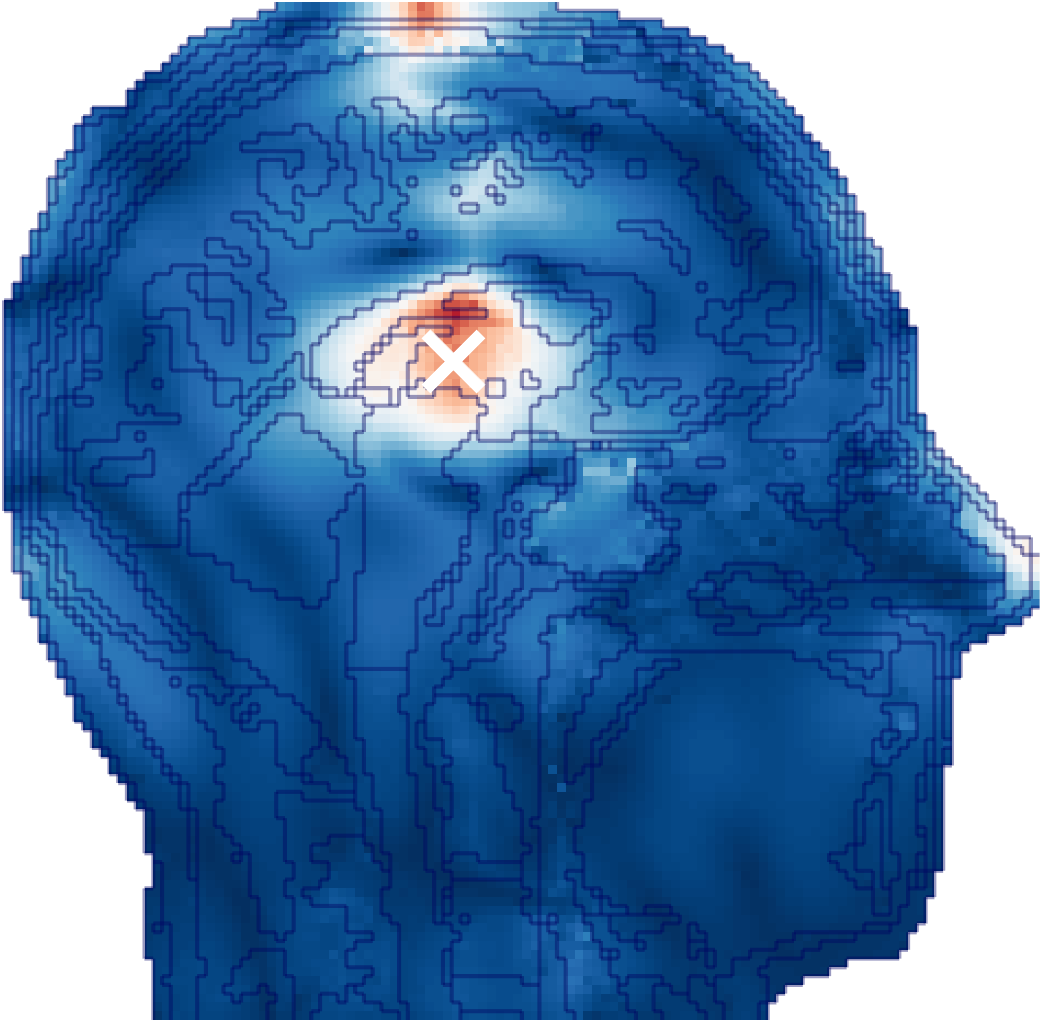}
        \hfil
        \includegraphics[width=0.25\linewidth]{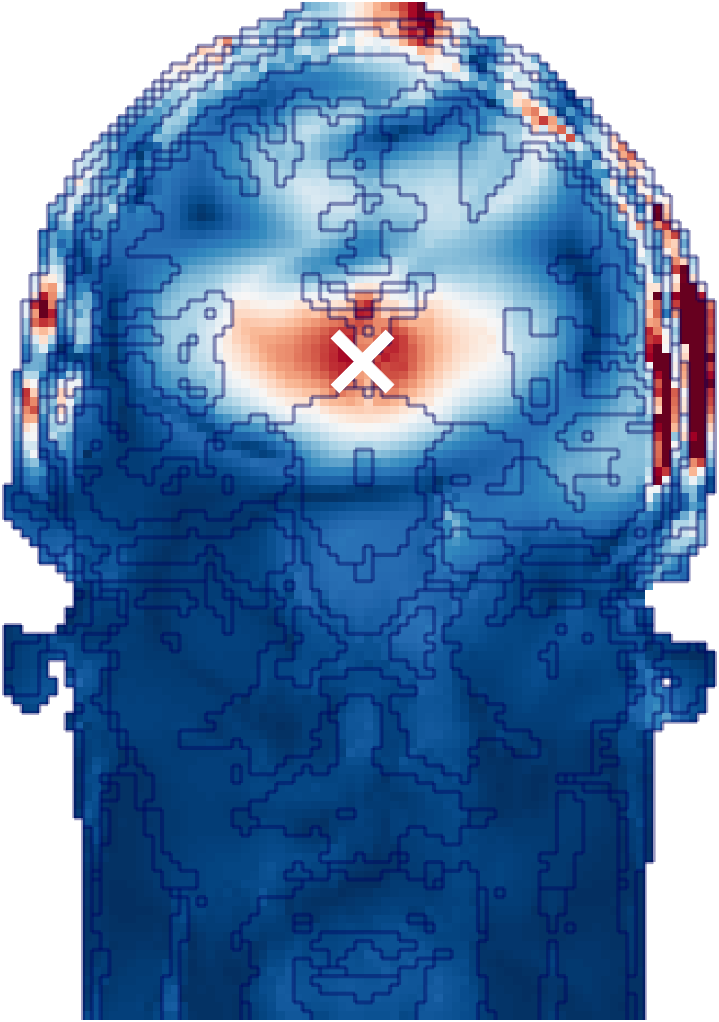} 
        \hfil
        \includegraphics[width=0.25\linewidth]{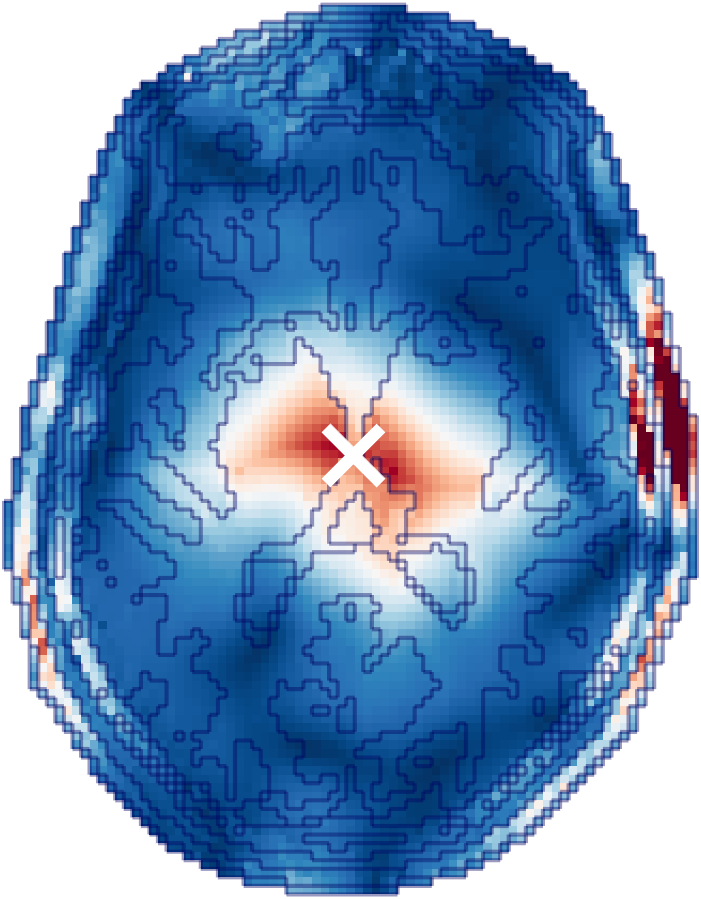} 
        \\\vspace{5pt}
        \includegraphics[width=0.35\linewidth]{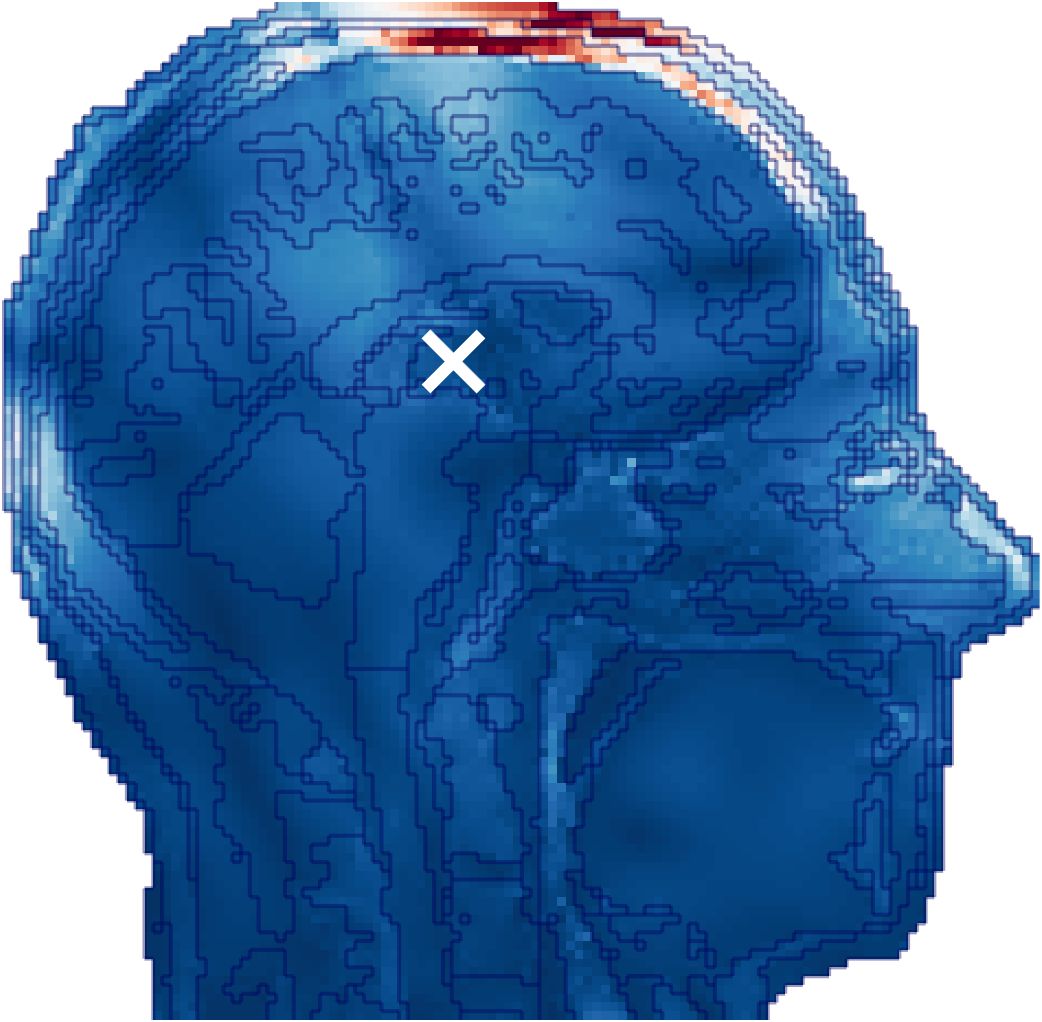}
        \hfil
        \includegraphics[width=0.25\linewidth]{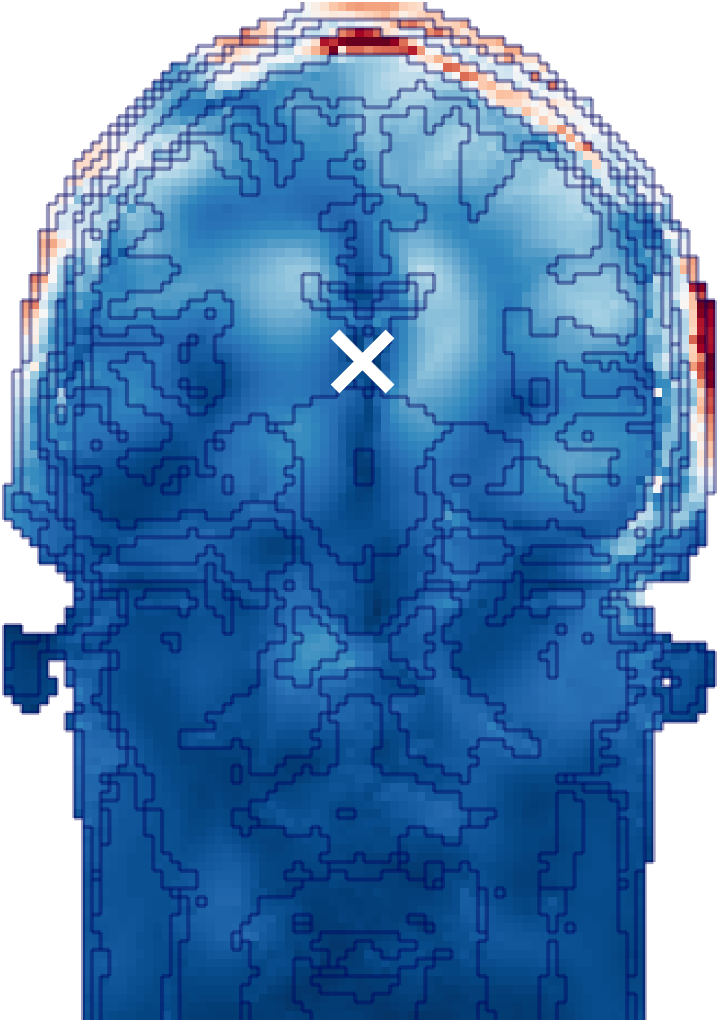} 
        \hfil
        \includegraphics[width=0.25\linewidth]{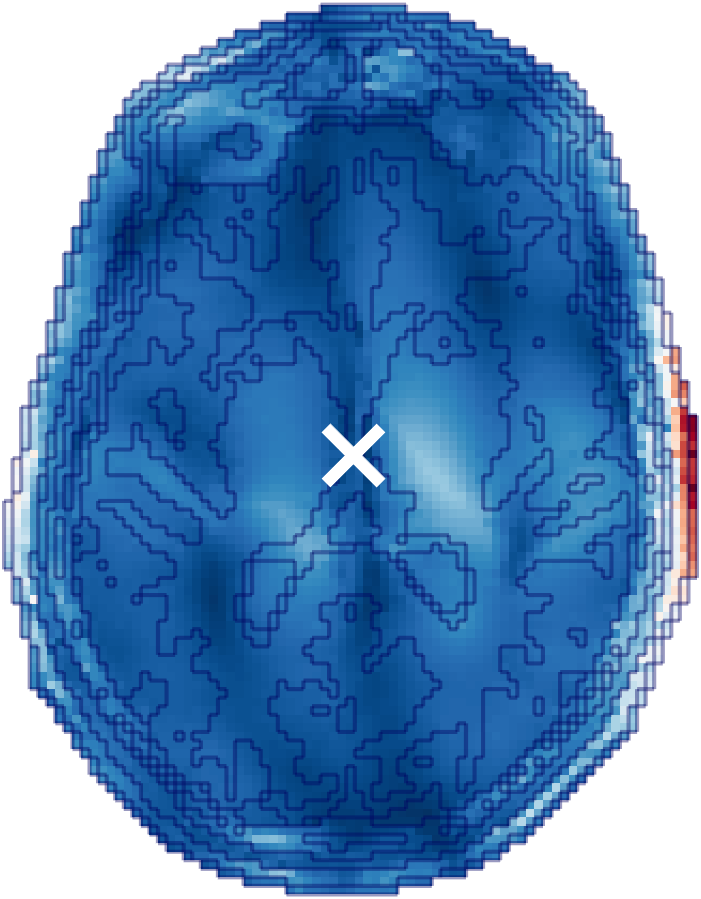} 
        \\\vspace{10pt}
        \includegraphics[width=0.8\linewidth]{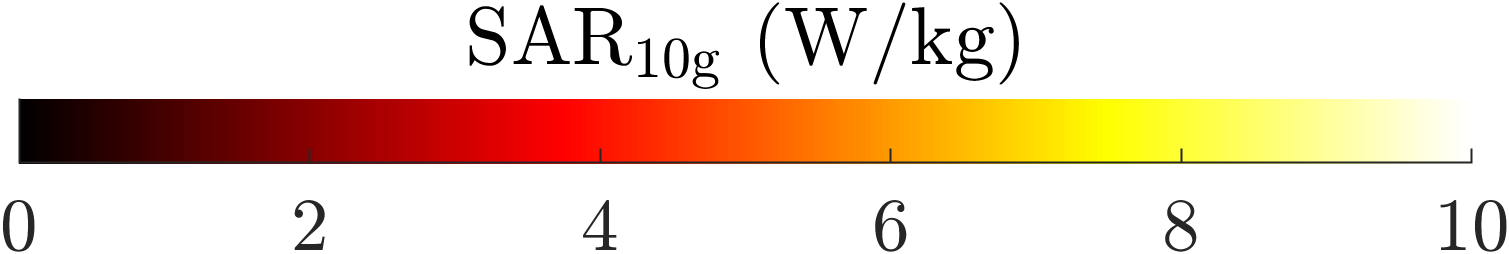}
        \\\vspace{5pt}
        \includegraphics[width=0.35\linewidth]{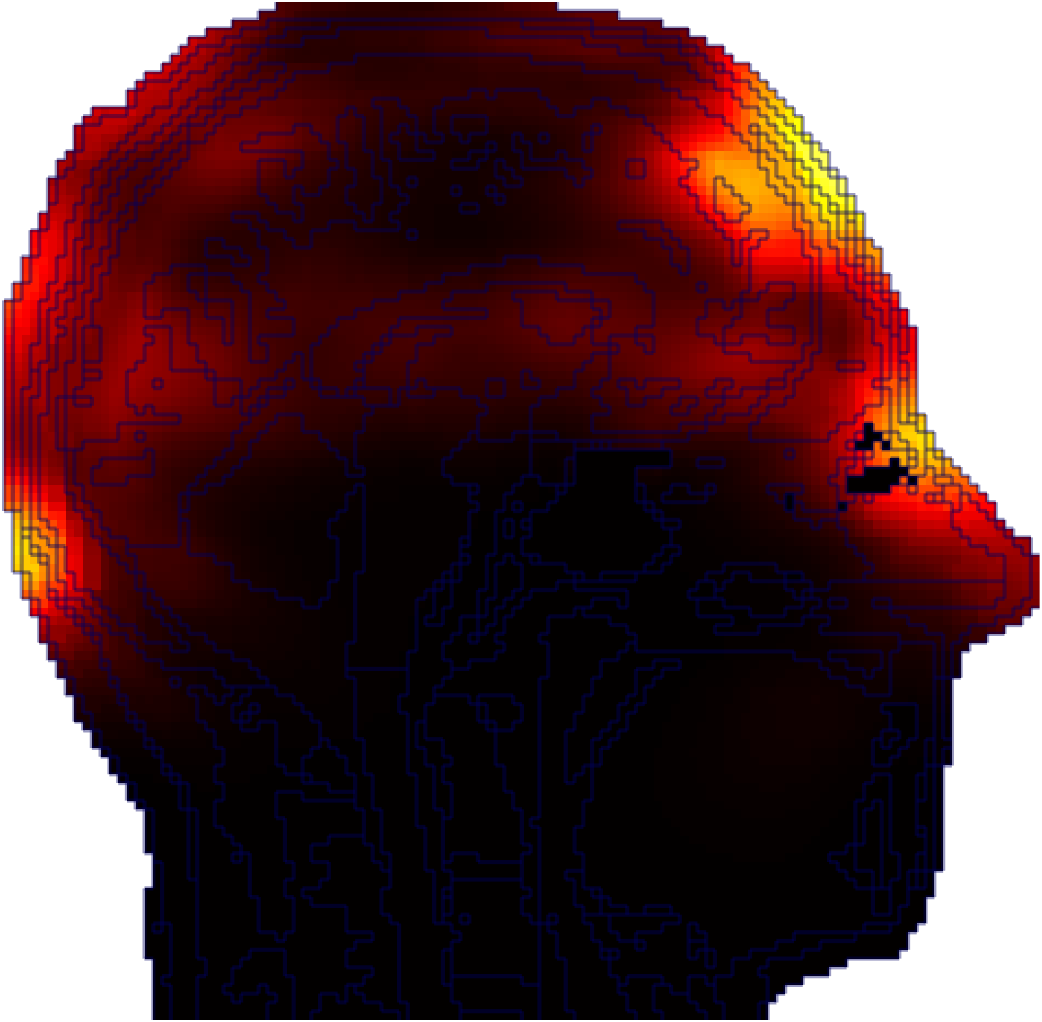}
        \hfil
        \includegraphics[width=0.25\linewidth]{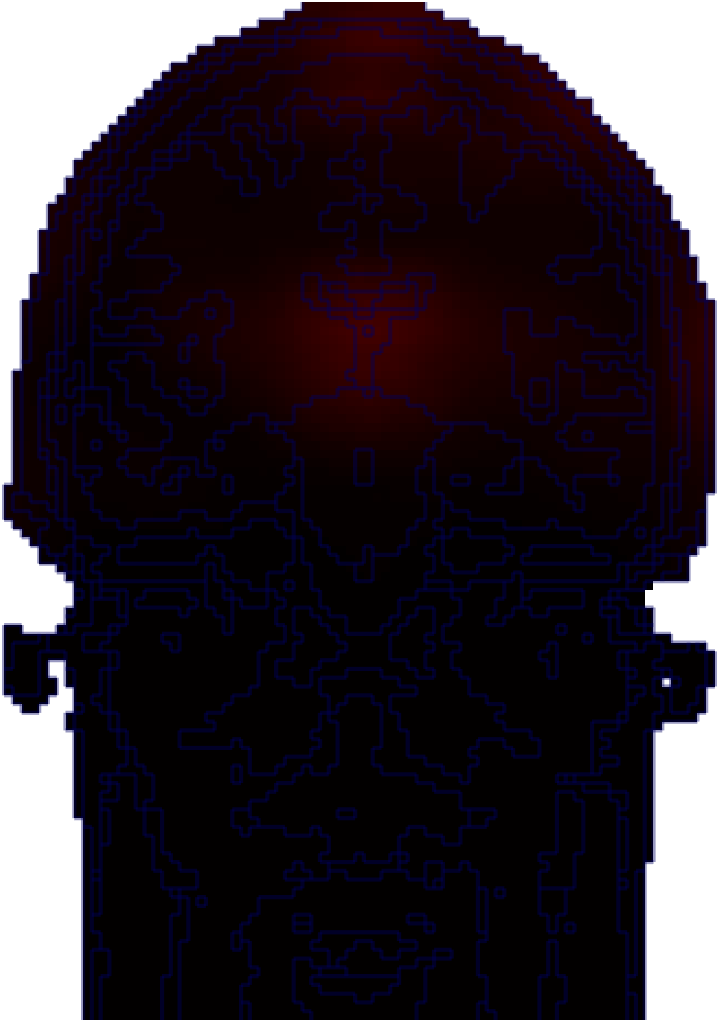} 
        \hfil
        \includegraphics[width=0.25\linewidth]{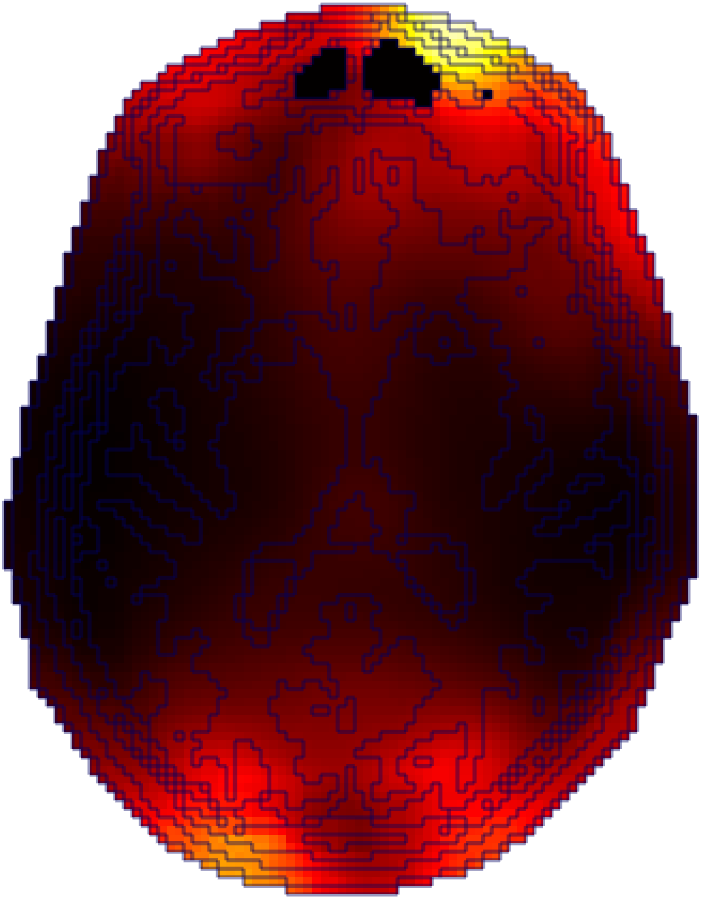} 
        \end{minipage} 
        \label{fig:field_distribution_x}}
\hfill
    \subfloat[]{ 
        \begin{minipage}{0.31\textwidth} 
        \centering 
                \includegraphics[width=0.8\linewidth]{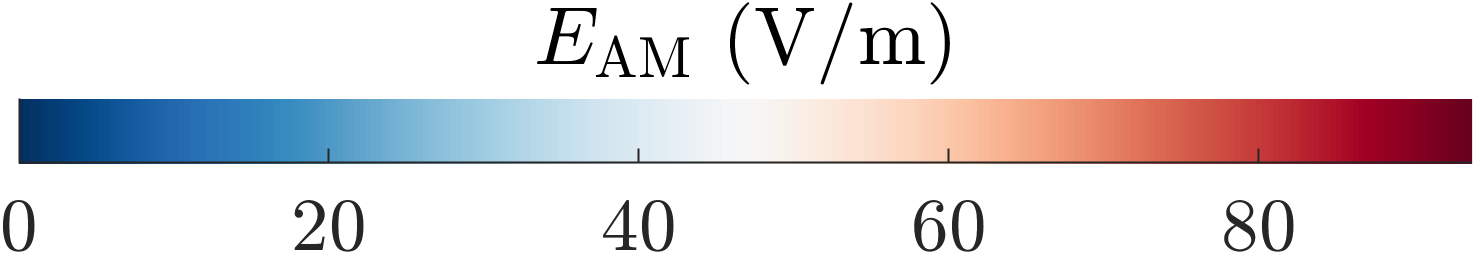}
        \\\vspace{5pt}
        \includegraphics[width=0.35\linewidth]{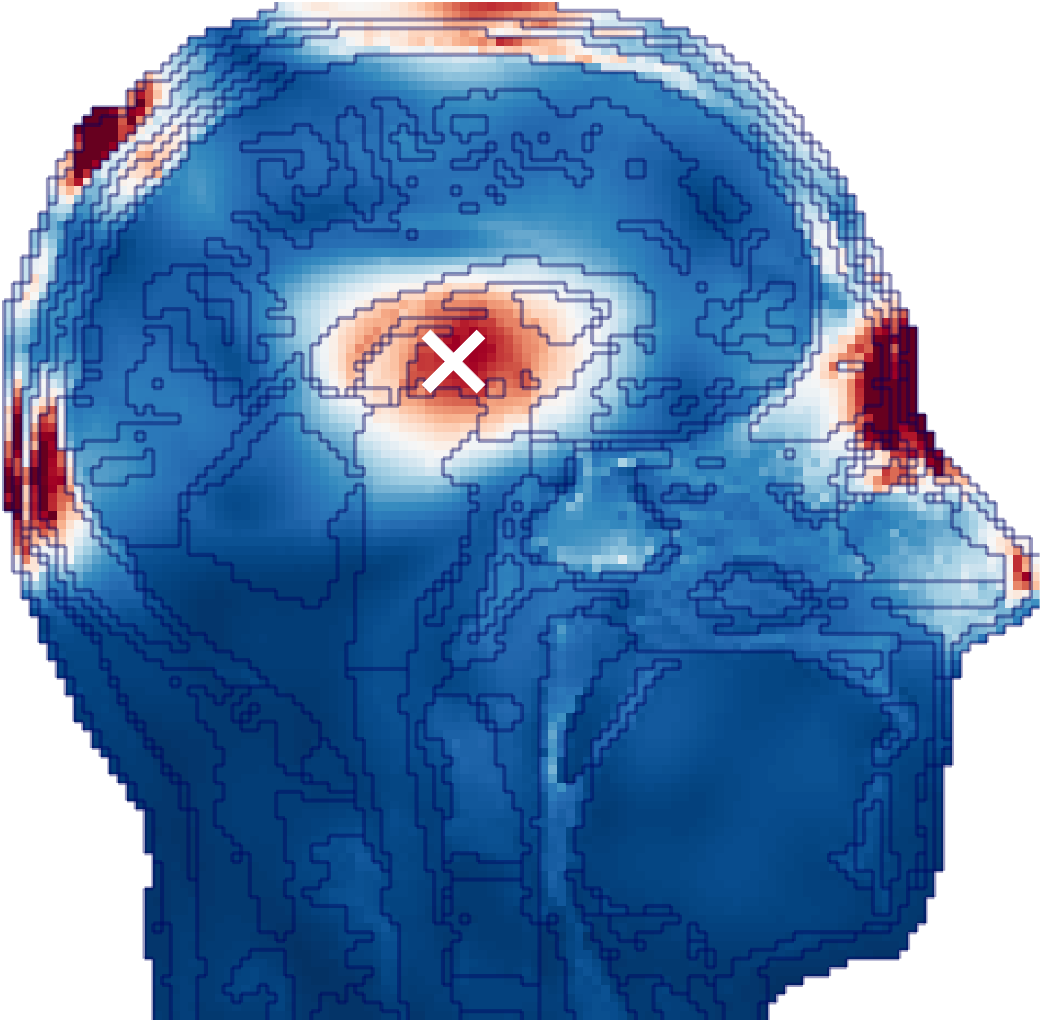}
        \hfil
        \includegraphics[width=0.25\linewidth]{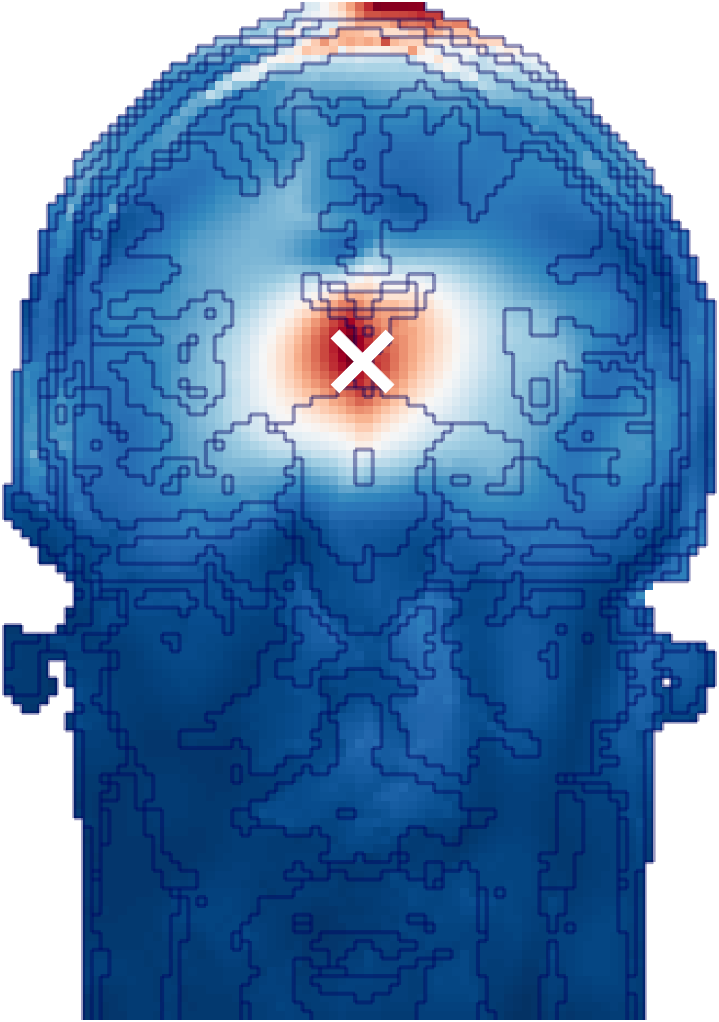} 
        \hfil
        \includegraphics[width=0.25\linewidth]{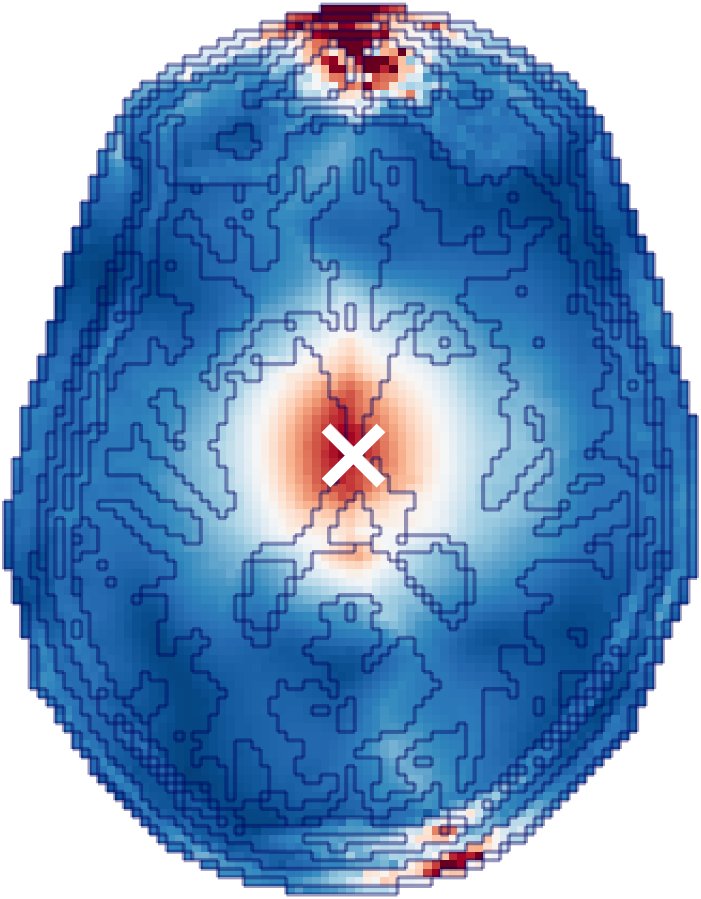} 
        \\\vspace{5pt}
        \includegraphics[width=0.35\linewidth]{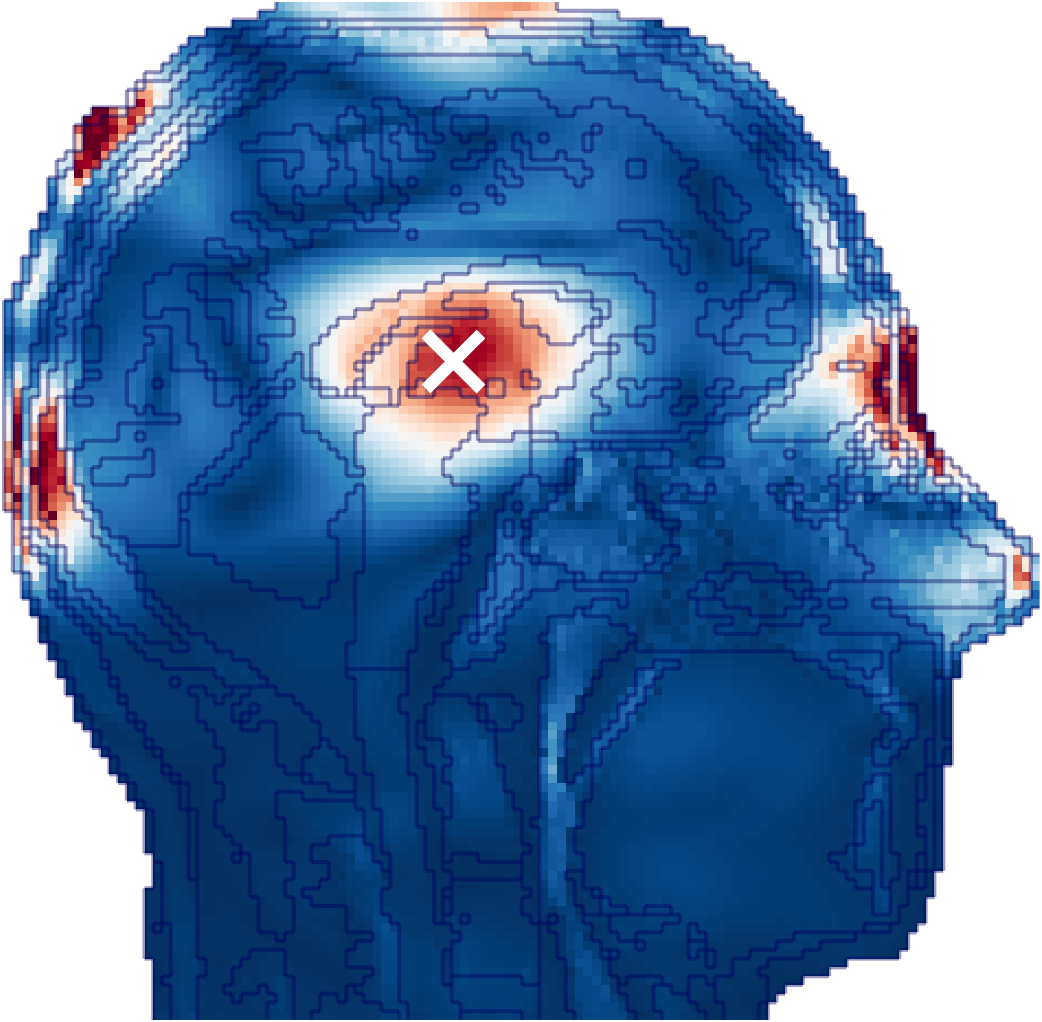}
        \hfil
        \includegraphics[width=0.25\linewidth]{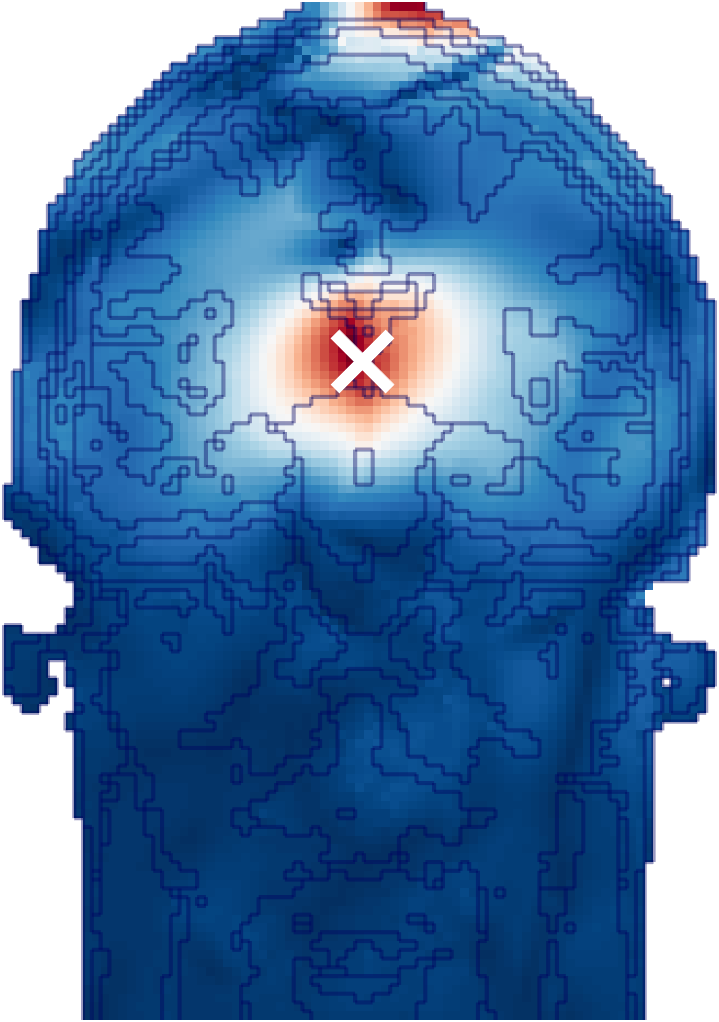} 
        \hfil
        \includegraphics[width=0.25\linewidth]{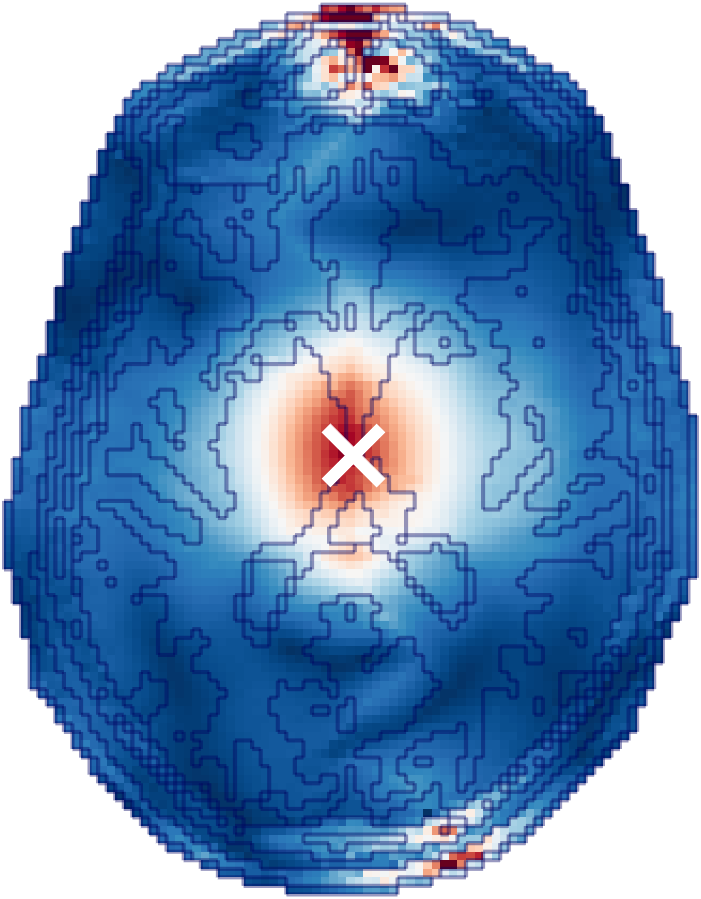} 
        \\\vspace{5pt}
        \includegraphics[width=0.35\linewidth]{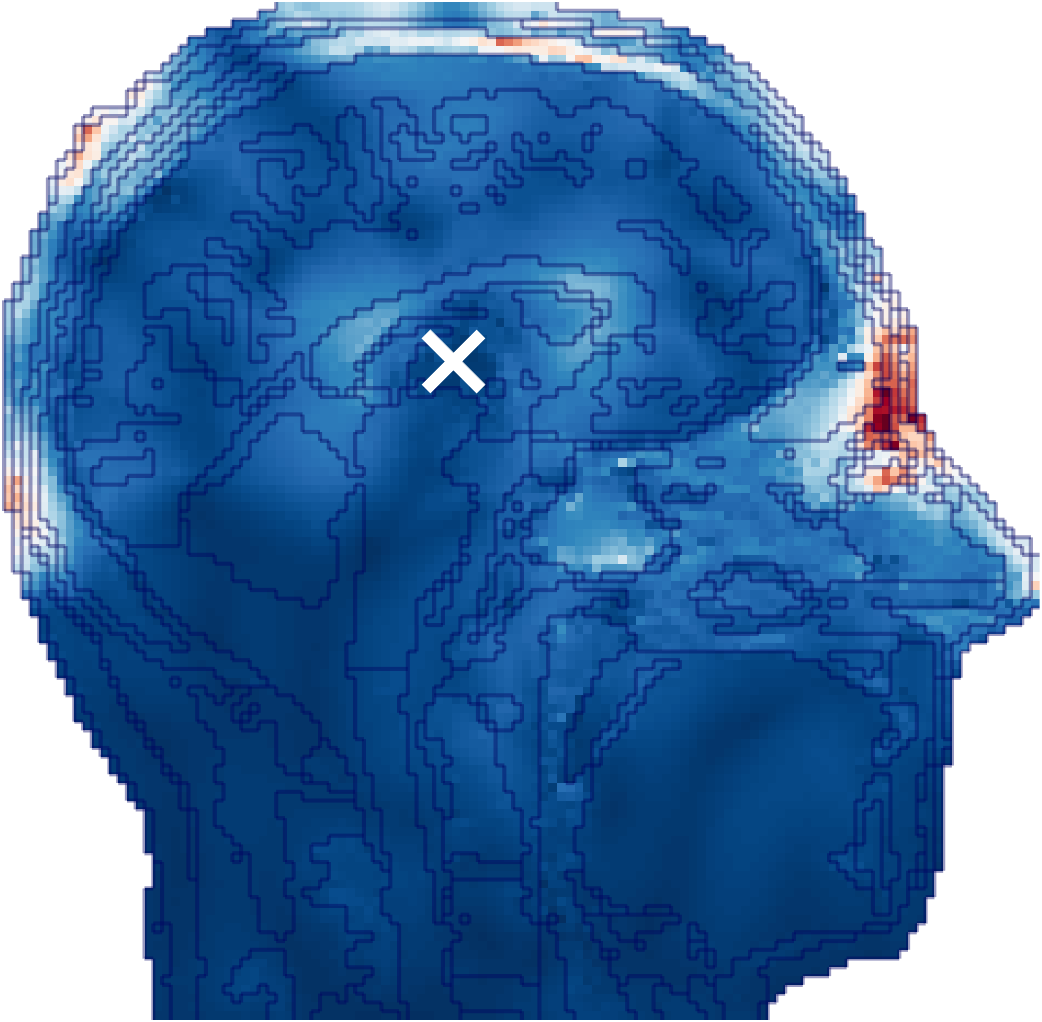}
        \hfil
        \includegraphics[width=0.25\linewidth]{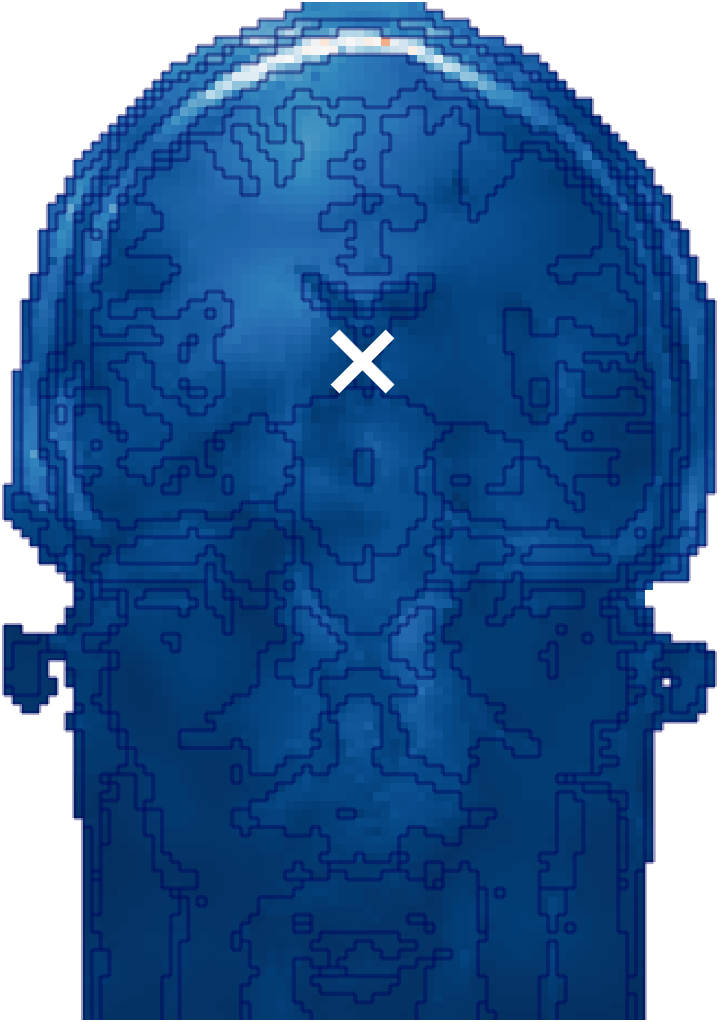} 
        \hfil
        \includegraphics[width=0.25\linewidth]{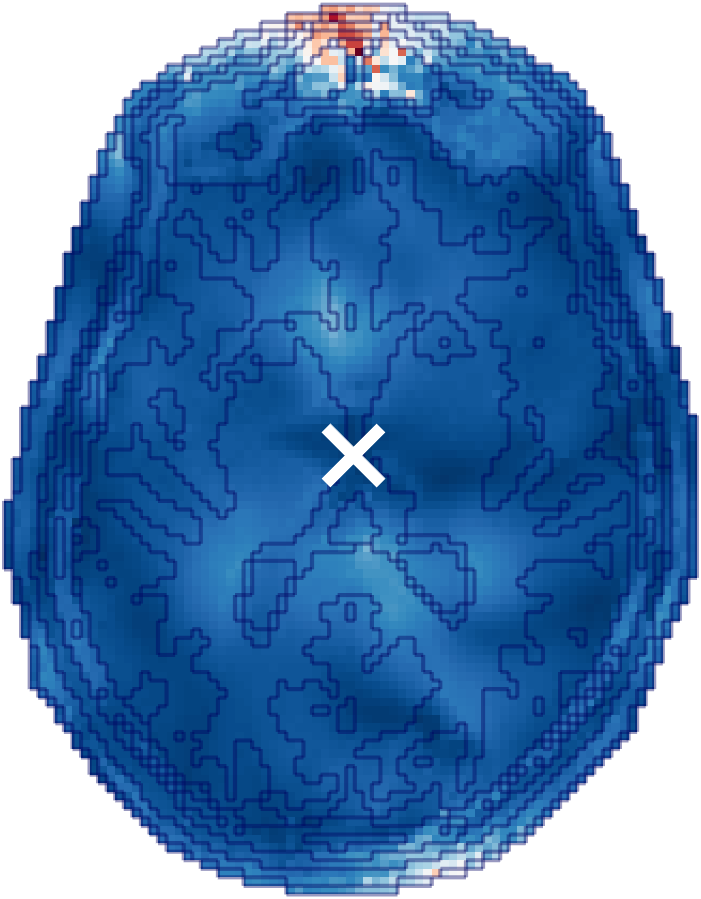} 
        \\\vspace{10pt}
        \includegraphics[width=0.8\linewidth]{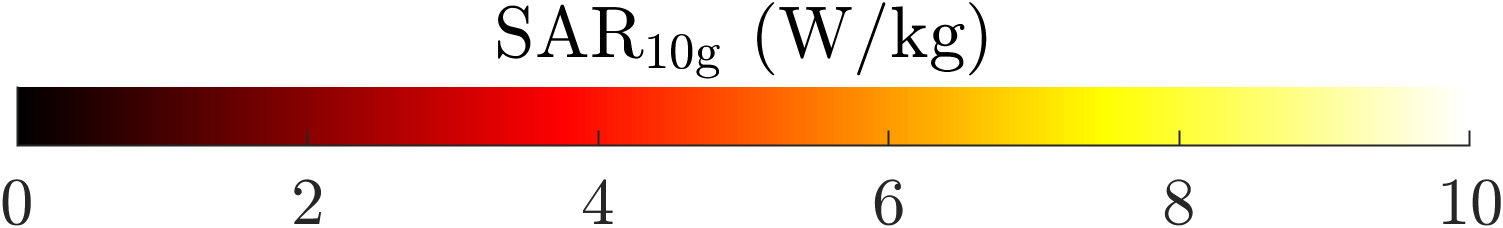}
        \\\vspace{5pt}
        \includegraphics[width=0.35\linewidth]{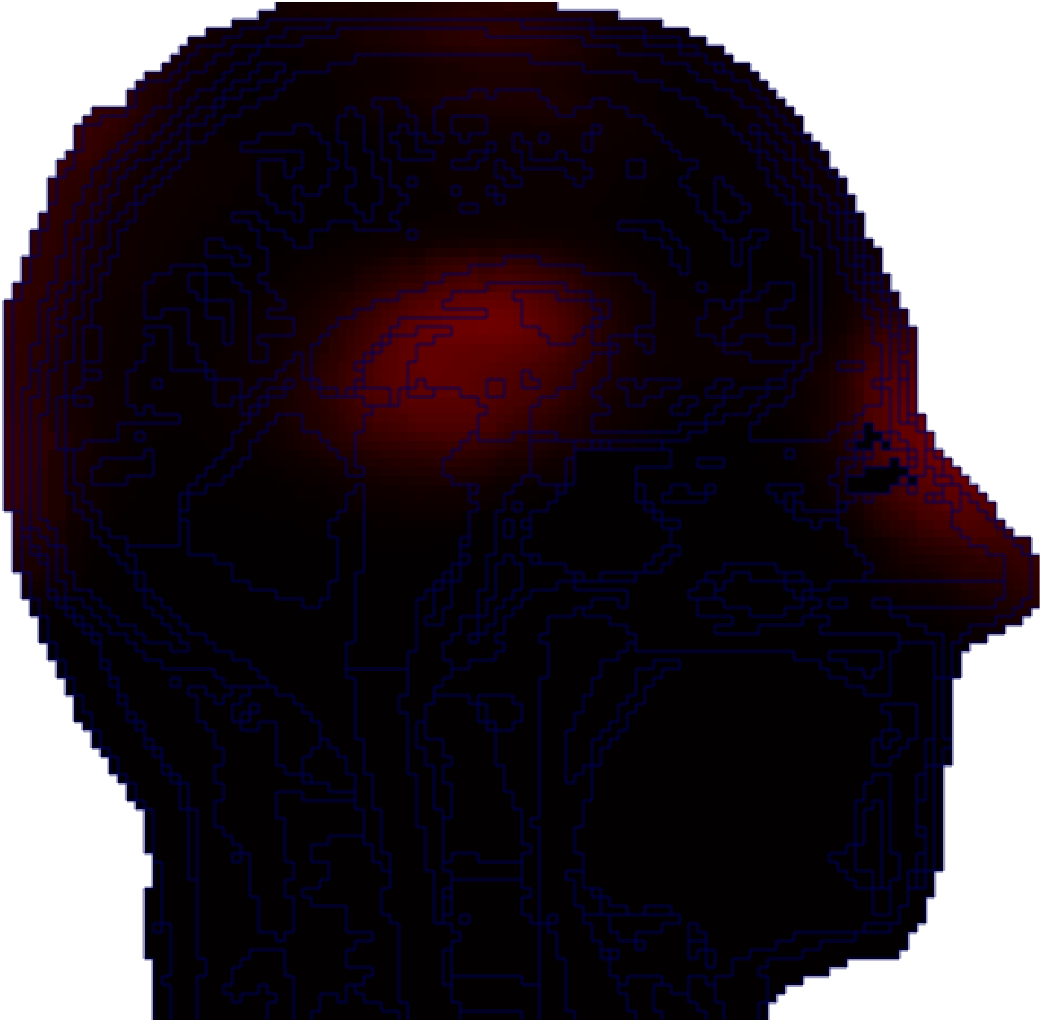}
        \hfil
        \includegraphics[width=0.25\linewidth]{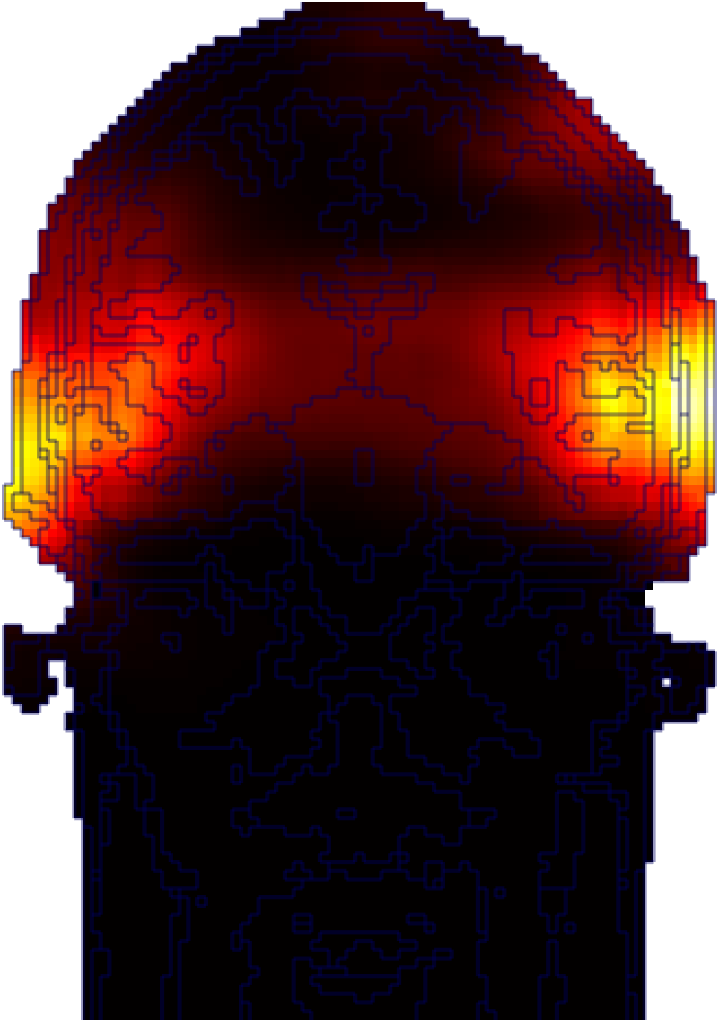} 
        \hfil
        \includegraphics[width=0.25\linewidth]{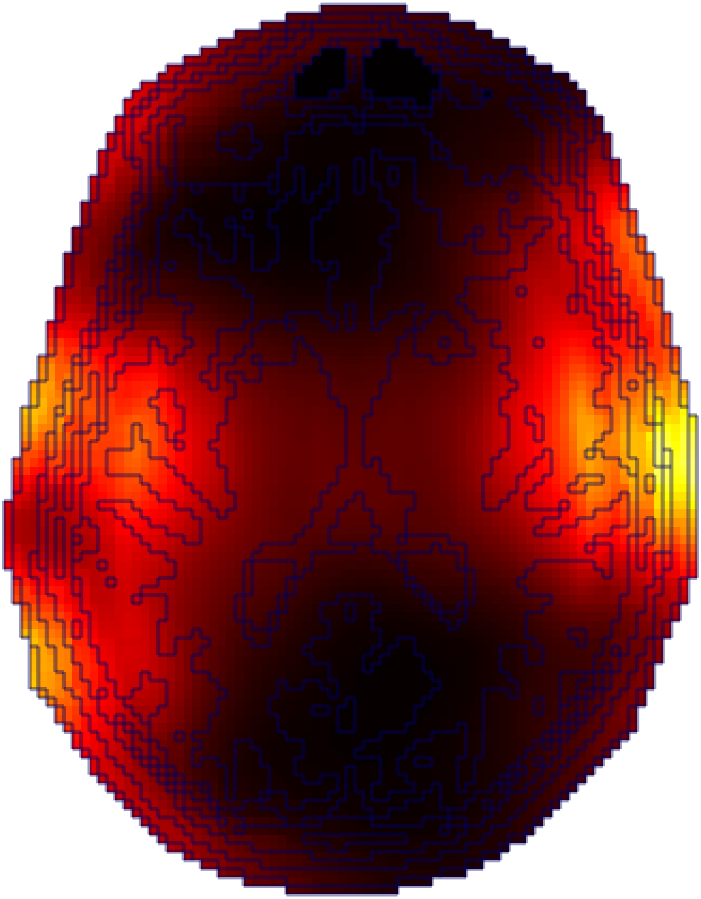} 
        \end{minipage} 
        \label{fig:field_distribution_y}}
\hfill
    \subfloat[]{ 
        \begin{minipage}{0.31\textwidth} 
        \centering 
                \includegraphics[width=0.8\linewidth]{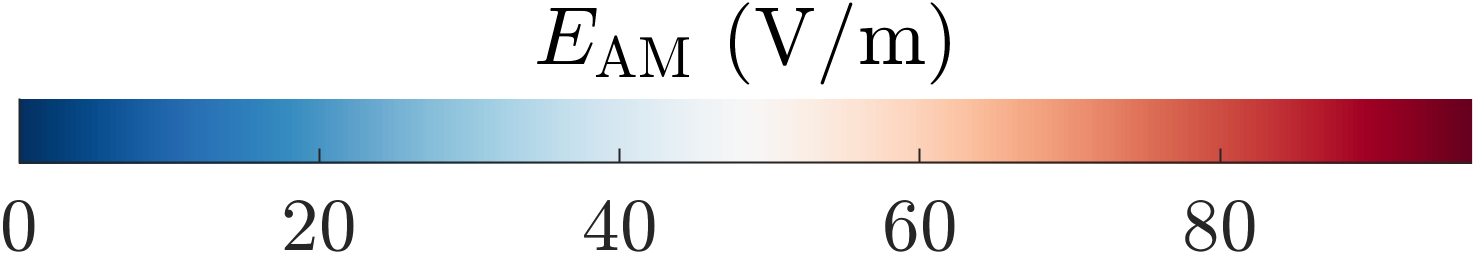}
        \\\vspace{5pt}
        \includegraphics[width=0.35\linewidth]{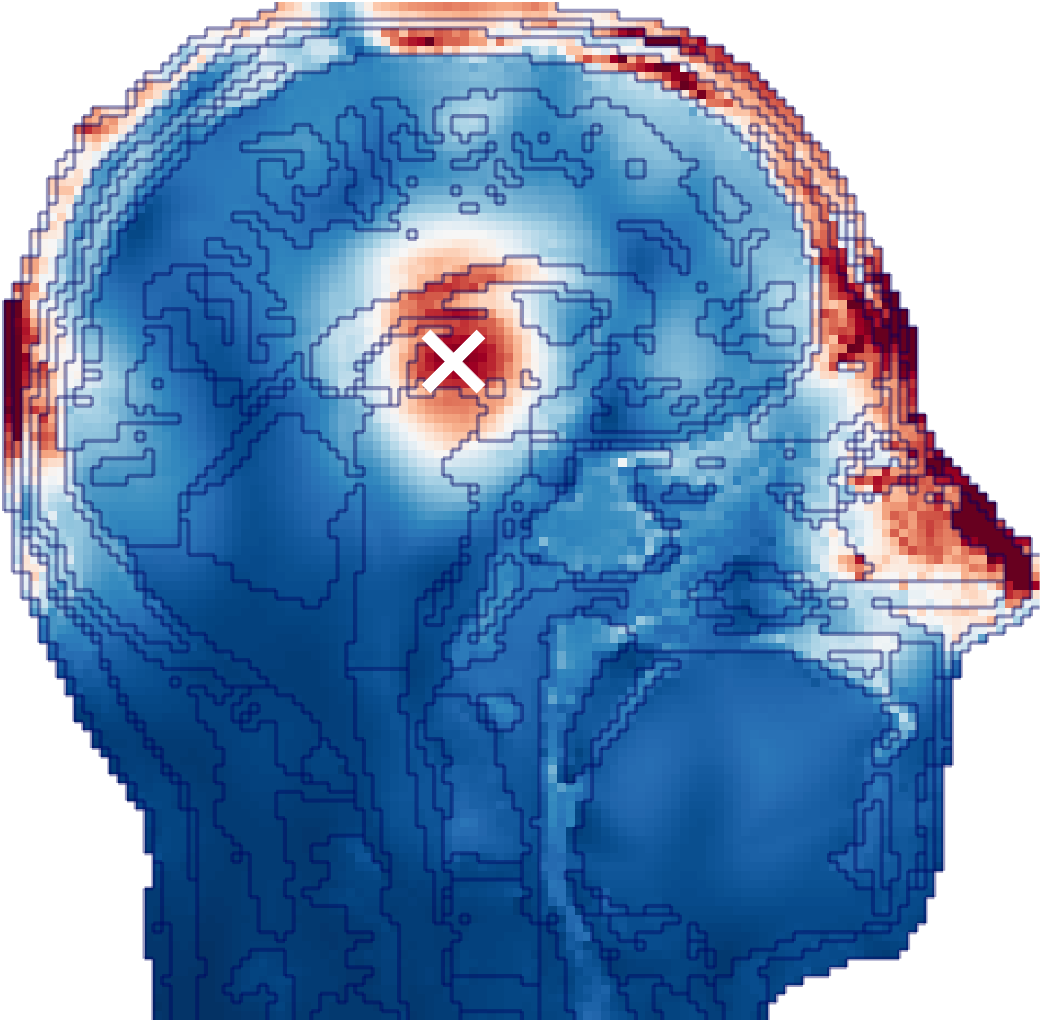}
        \hfil
        \includegraphics[width=0.25\linewidth]{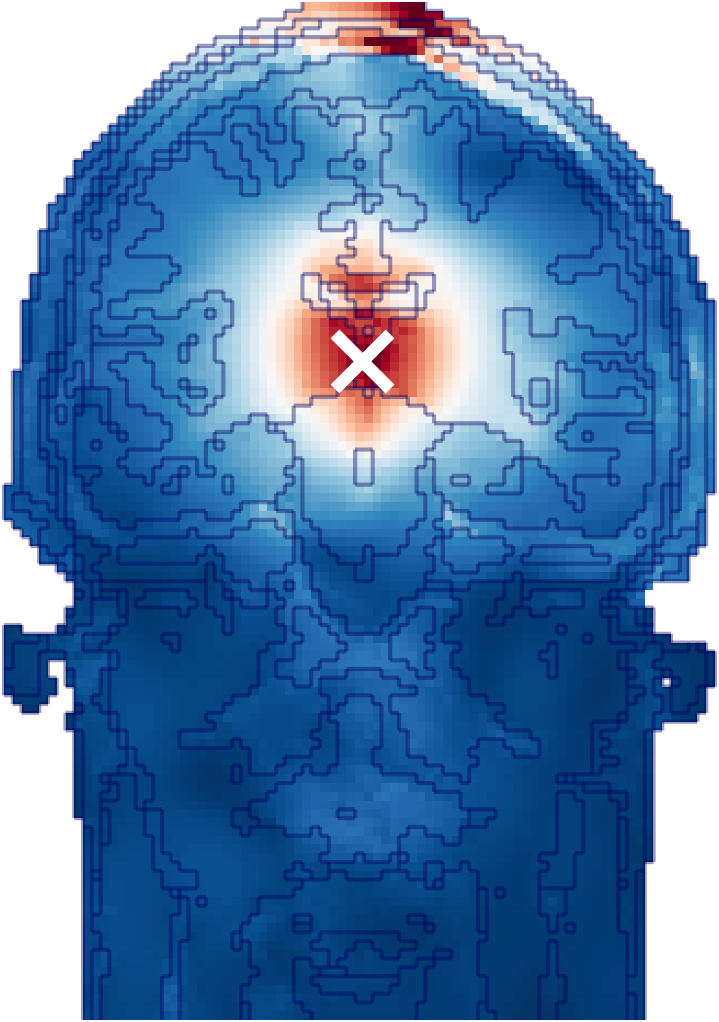} 
        \hfil
        \includegraphics[width=0.25\linewidth]{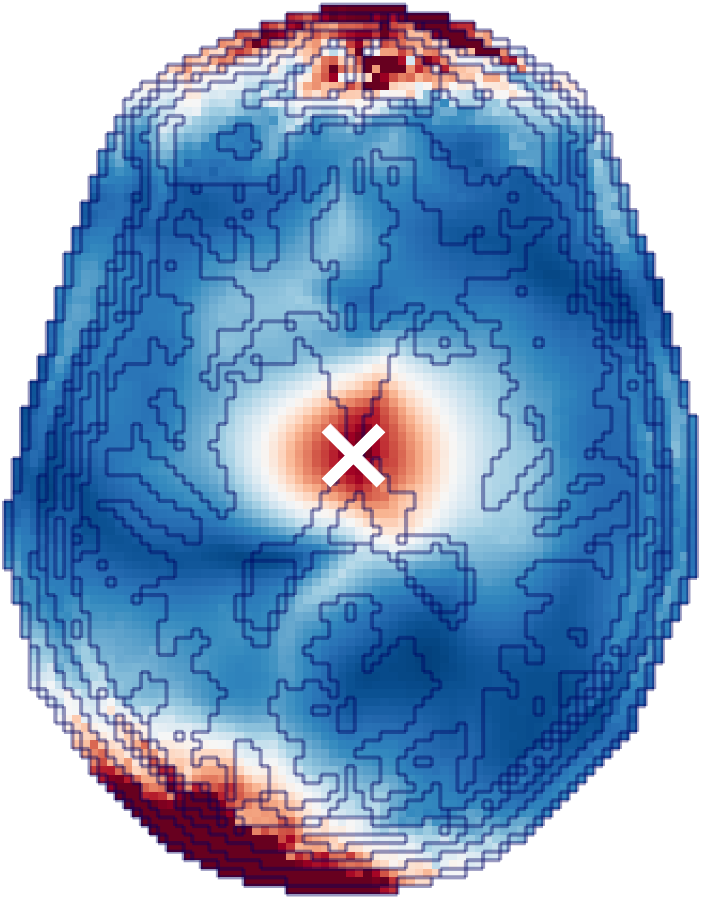} 
        \\\vspace{5pt}
        \includegraphics[width=0.35\linewidth]{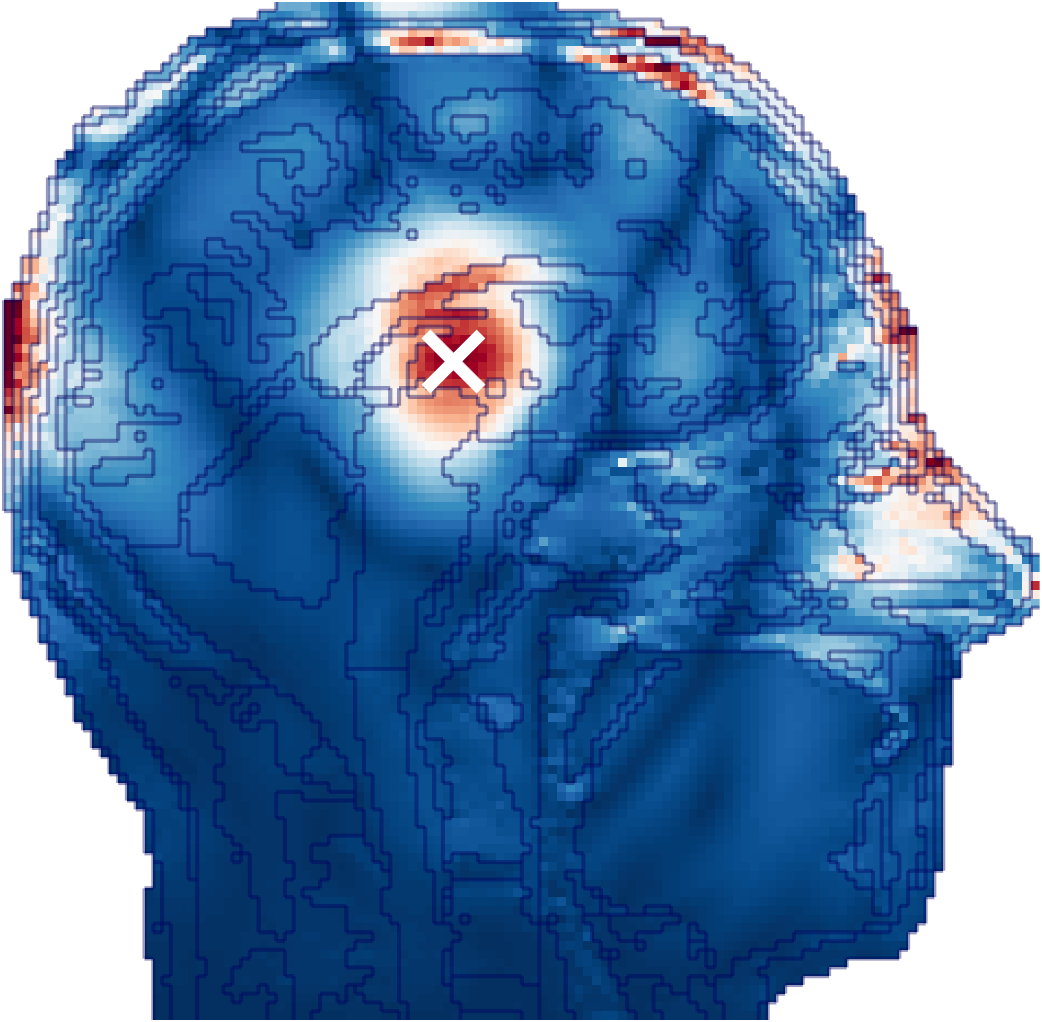}
        \hfil
        \includegraphics[width=0.25\linewidth]{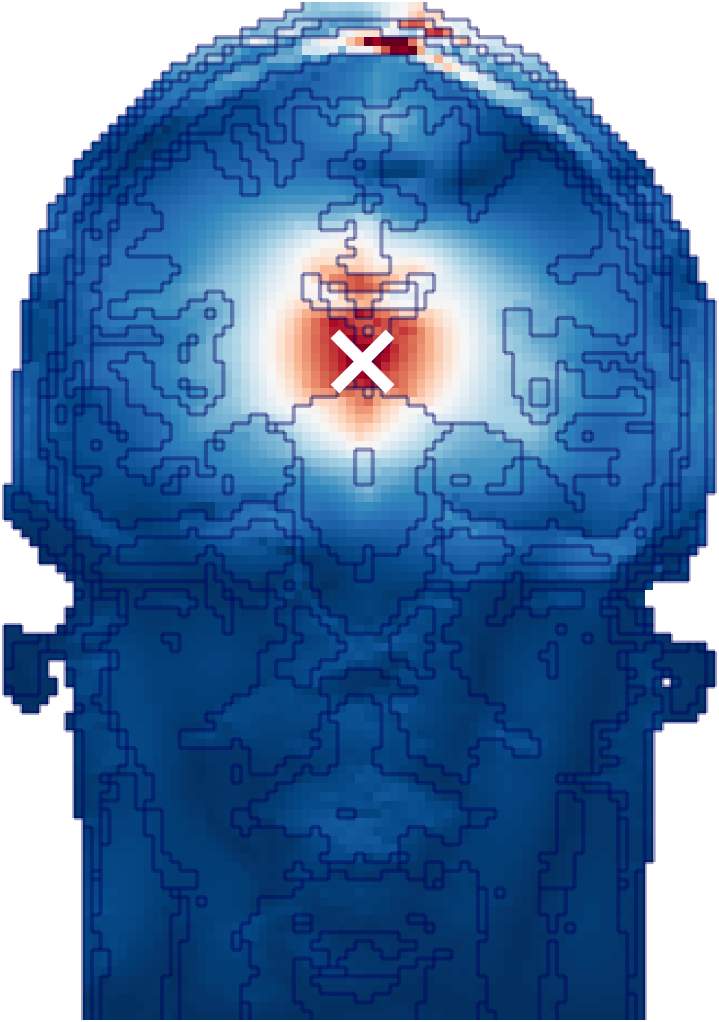} 
        \hfil
        \includegraphics[width=0.25\linewidth]{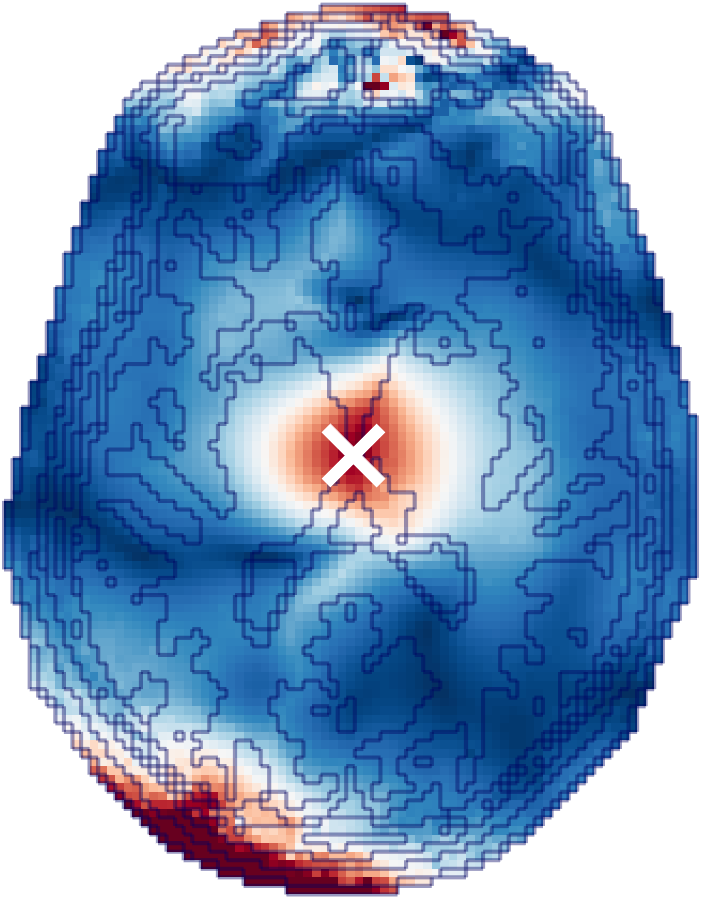} 
        \\\vspace{5pt}
        \includegraphics[width=0.35\linewidth]{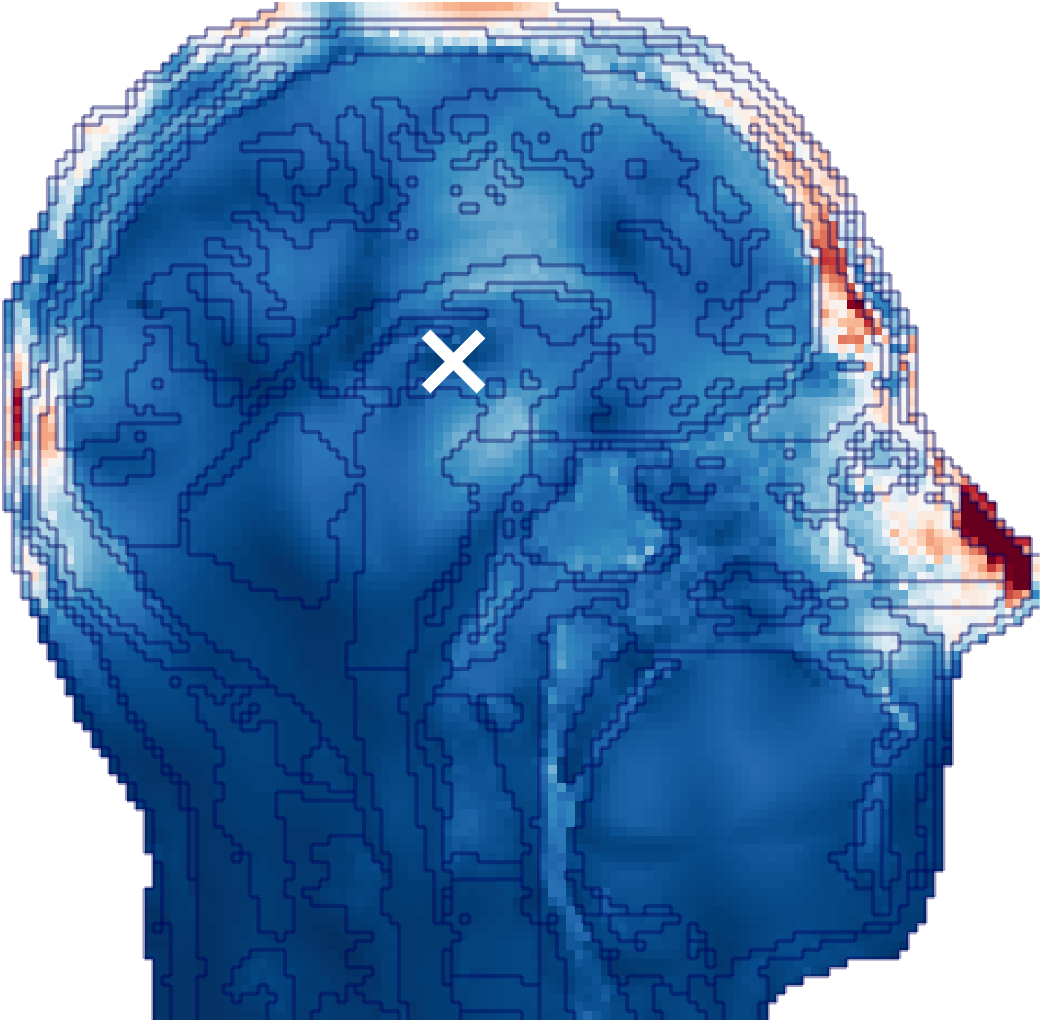}
        \hfil
        \includegraphics[width=0.25\linewidth]{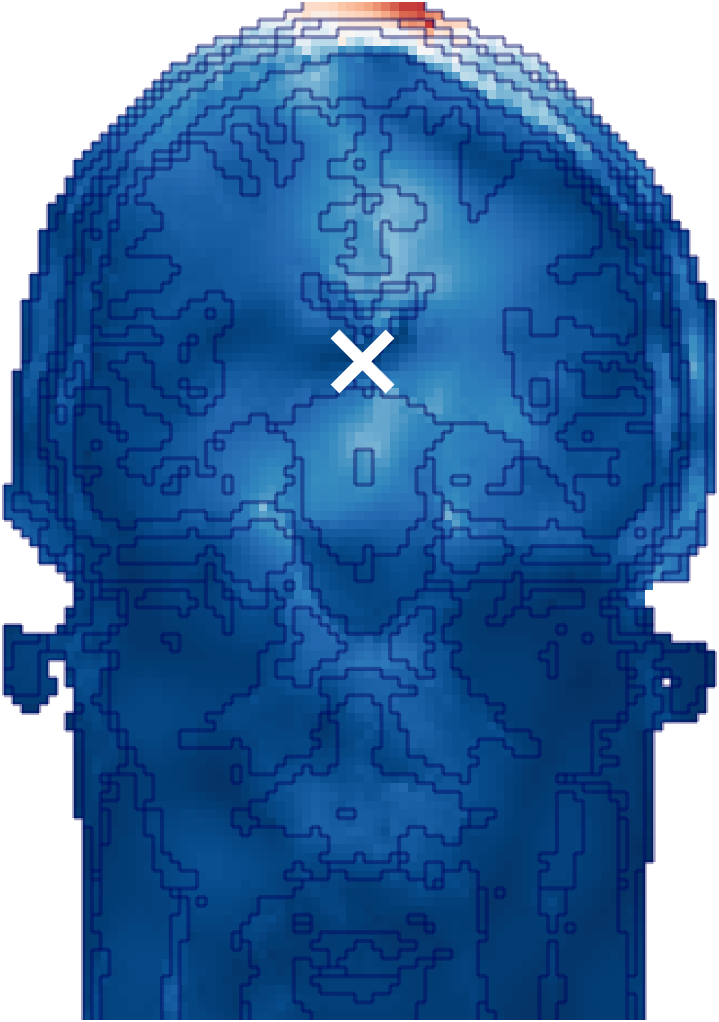} 
        \hfil
        \includegraphics[width=0.25\linewidth]{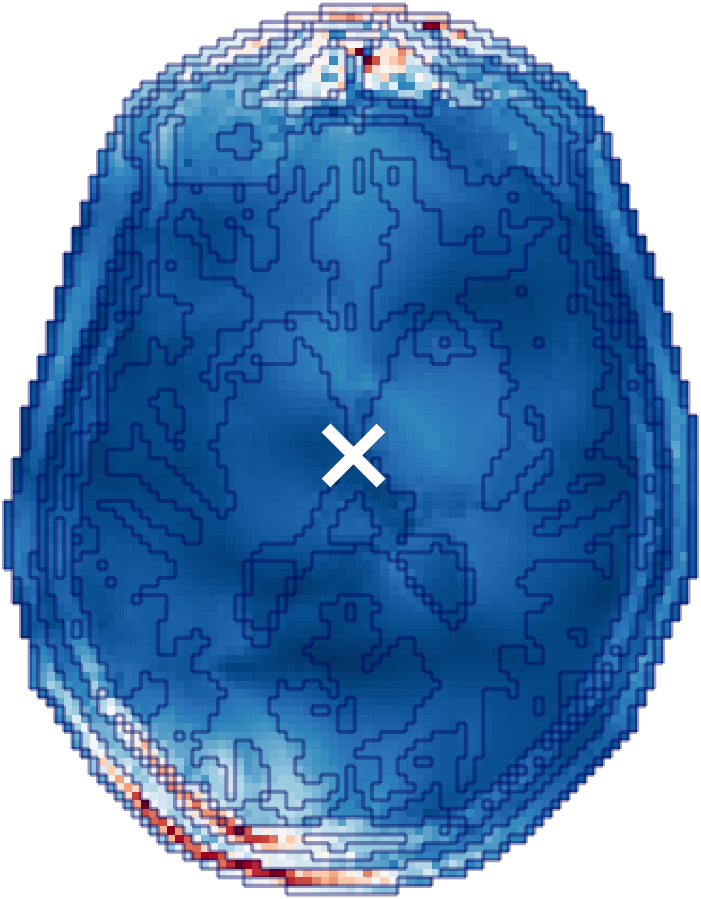} 
        \\\vspace{10pt}
        \includegraphics[width=0.8\linewidth]{figures/sim_43_SAR_CB.png}
        \\\vspace{5pt}
        \includegraphics[width=0.35\linewidth]{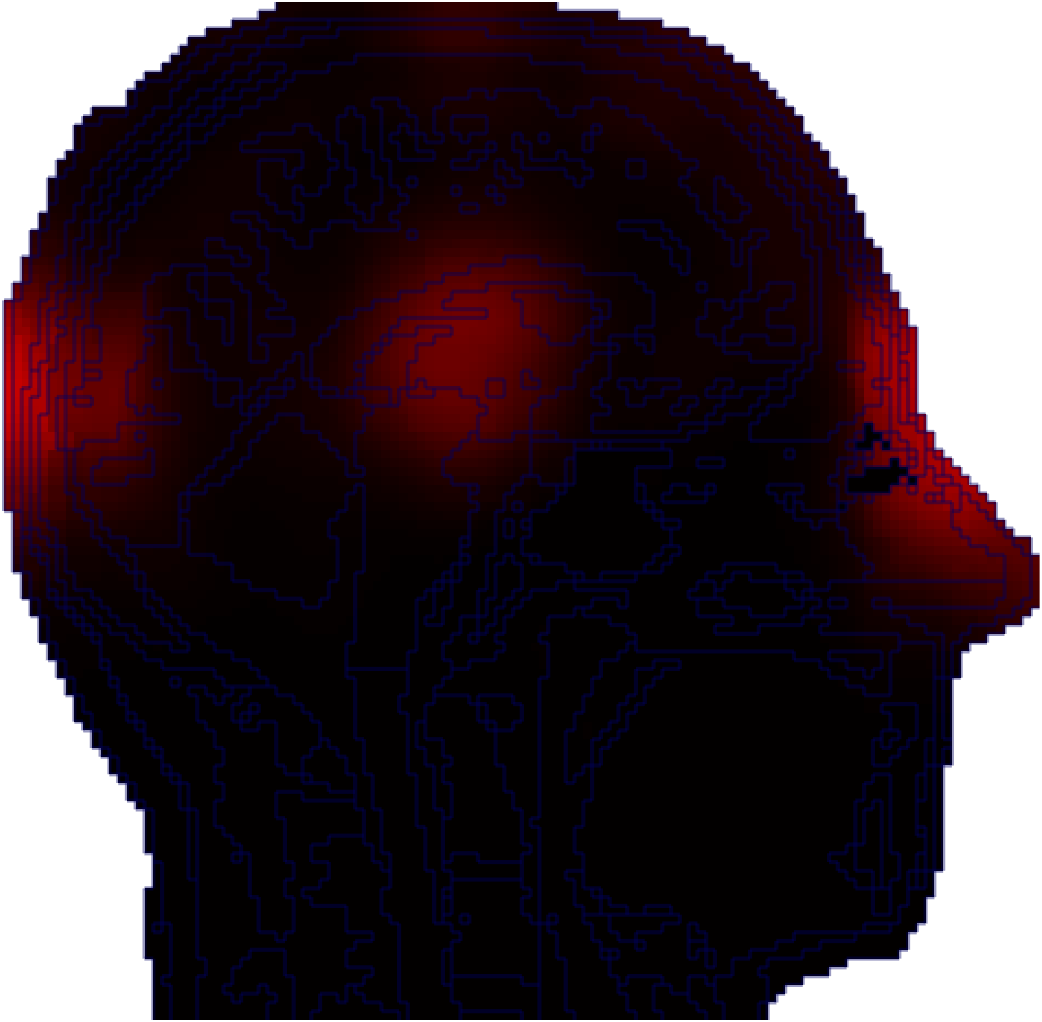}
        \hfil
        \includegraphics[width=0.25\linewidth]{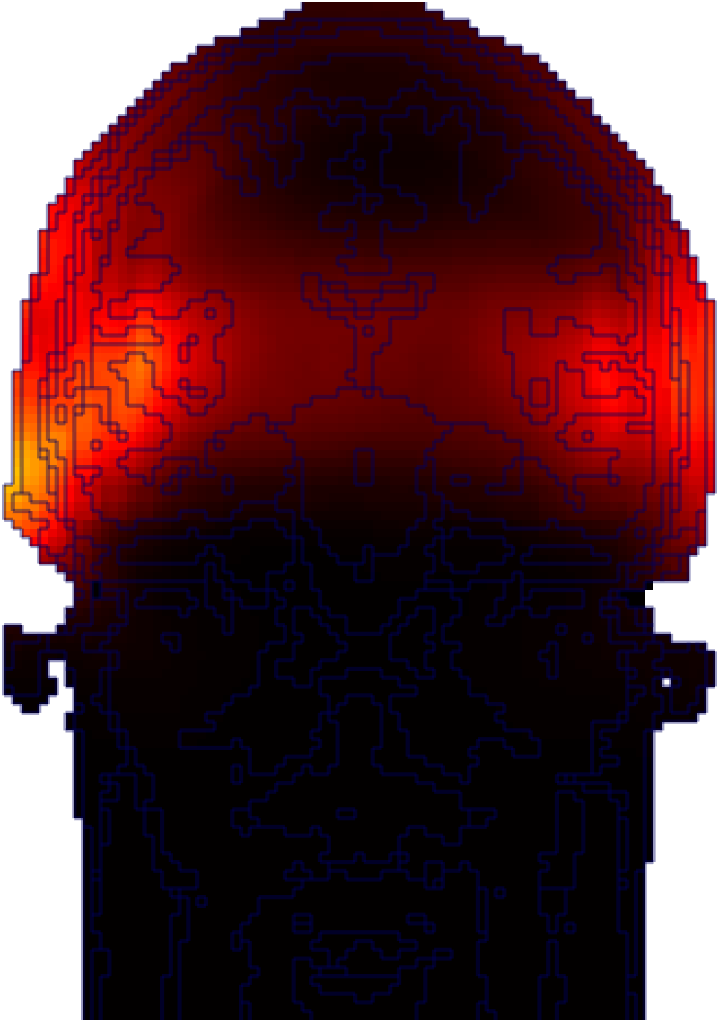} 
        \hfil
        \includegraphics[width=0.25\linewidth]{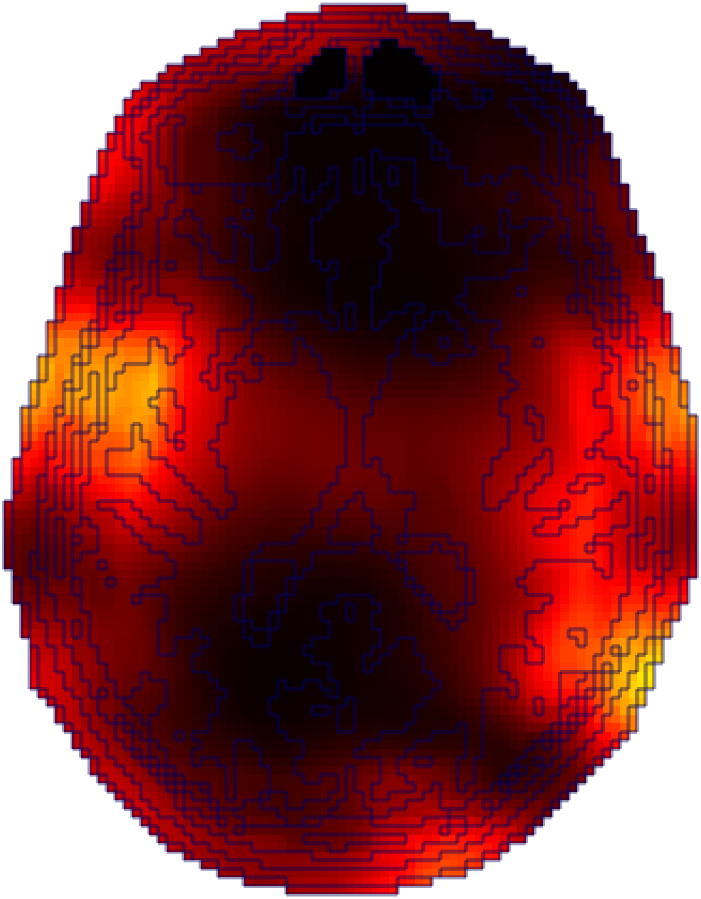} 
        \end{minipage} 
        \label{fig:field_distribution_z}}
\caption{Spatial distributions of the generated envelope fields for the three optimization directions: (a) $\dhat=\xhat$, (b) $\dhat=\yhat$, and (c) $\dhat=\zhat$. For each configuration, the first, second, and third rows show the total ($\EAMtot$), parallel ($\EAMpar$), and perpendicular ($\EAMperp$) envelope fields, respectively, while the fourth row shows the corresponding $\SAR$ distribution. All envelope-field plots exhibit spatial localization around the target location, marked with a white cross.} 
\label{fig:field_distribution} 
\end{figure*}

The spatial distributions of the total, parallel, and perpendicular envelope fields, $\EAMtot$, $\EAMpar$, and $\EAMperp$, respectively, are shown in Fig.~\ref{fig:field_distribution} for the three optimization directions $\dhat\in\{\xhat,\yhat,\zhat\}$. The corresponding $\SAR$ distributions are also included. In all cases, the envelope field is localized around the target location, with the parallel envelope constituting the dominant contribution within the focal region. 

The quantitative performance metrics are summarized in Table~\ref{tab:base}, where each row corresponds to an independently optimized array. The envelope alignment ratio $\Rdhat$ remains high, above 0.96, for all cases. Furthermore, the peak parallel envelope intensity is comparable to the peak total envelope intensity, whereas the peak perpendicular envelope intensity remains substantially lower. The focality varied by less than 5\% across all optimization directions.

\newcommand{\tablestretch}{1.2}

\begin{table}[b!]
    \renewcommand{\arraystretch}{\tablestretch}
    \caption{Performance metrics of the proposed orientation-selective TI framework for three optimization directions $\dhat\in\{\xhat,\yhat,\zhat\}$. 
    }
    \label{tab:base}
    \centering
    \begin{tabular}{|c|c|c|c|c|c|}
    \hline
     Direction & \multicolumn{1}{c|}{Ratio} & \multicolumn{3}{c|}{Intensity (V/m)} & Focality (cm)
     \\
     \multicolumn{1}{|c|}{$\dhat$} & \multicolumn{1}{c|}{$R_{\parallel}^{\dhat}$}  & \multicolumn{1}{c}{$\Ipar$} & \multicolumn{1}{c}{$\Iperp$} & \multicolumn{1}{c|}{$\Itot$} & \multicolumn{1}{c|}{$F$}
     \\\hline\hline
     $\xhat$ & 0.968 & 76.0 & 27.1 & 77.6 & 3.57 
     \\
     $\yhat$ & 0.995 & 93.6 & 25.2 & 93.8 & 3.41 
     \\
     $\zhat$  & 0.979 & 95.2 & 28.9 & 96.8 & 3.43 
     \\\hline
    \end{tabular}
\end{table}

\subsection{Angular Characteristics of the Envelope Alignment Ratio}
\begin{figure*}[!t] 
\centering 
    \includegraphics[width=0.4\linewidth]{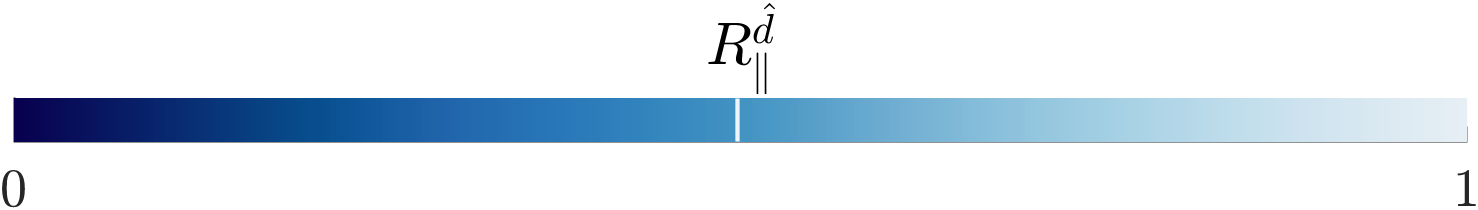}

    \subfloat[]{ 
         \includegraphics[width=0.28\linewidth]{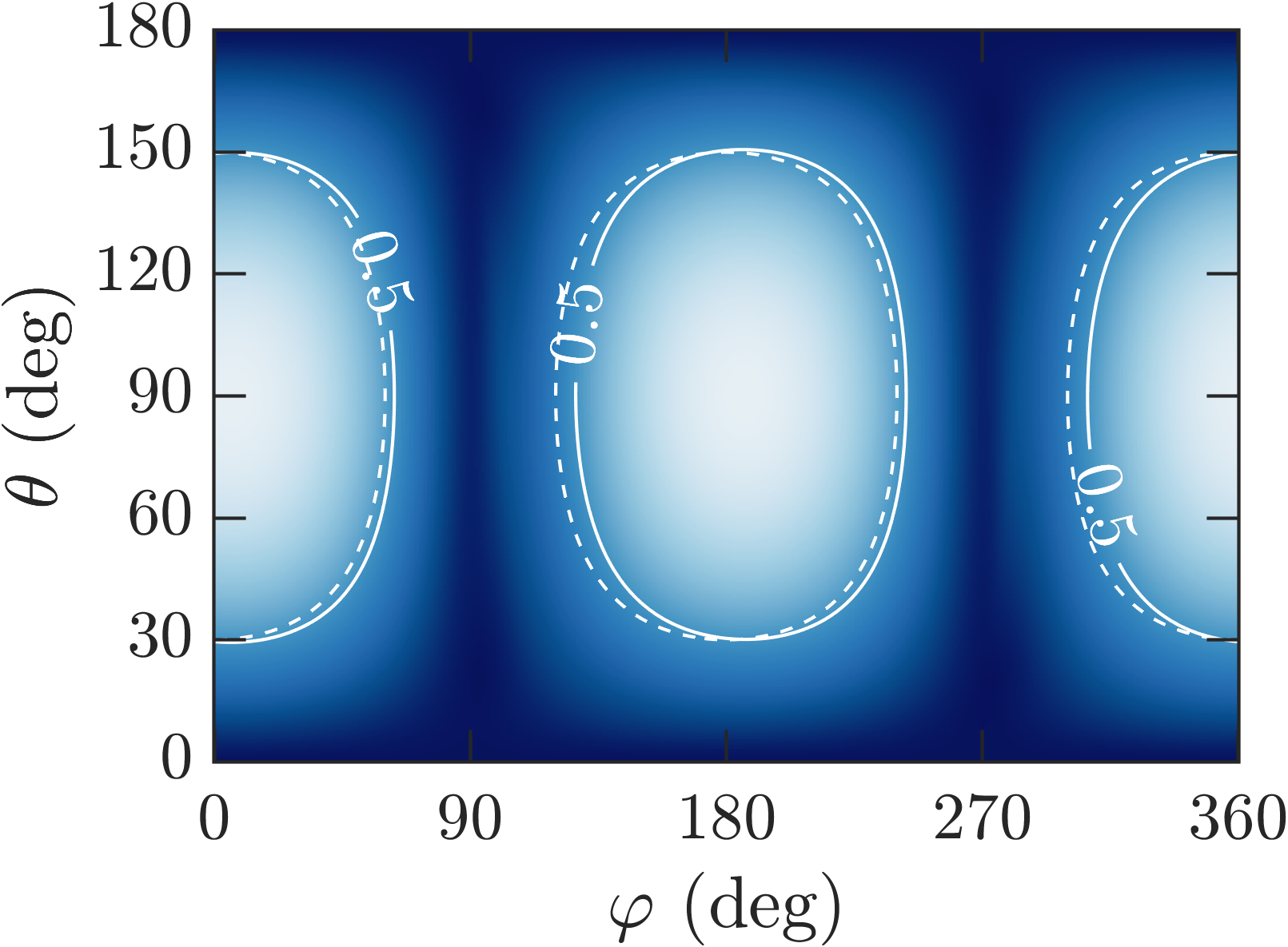}
        \label{fig:directionality_x}}
\hfill
    \subfloat[]{ 
         \includegraphics[width=0.28\linewidth]{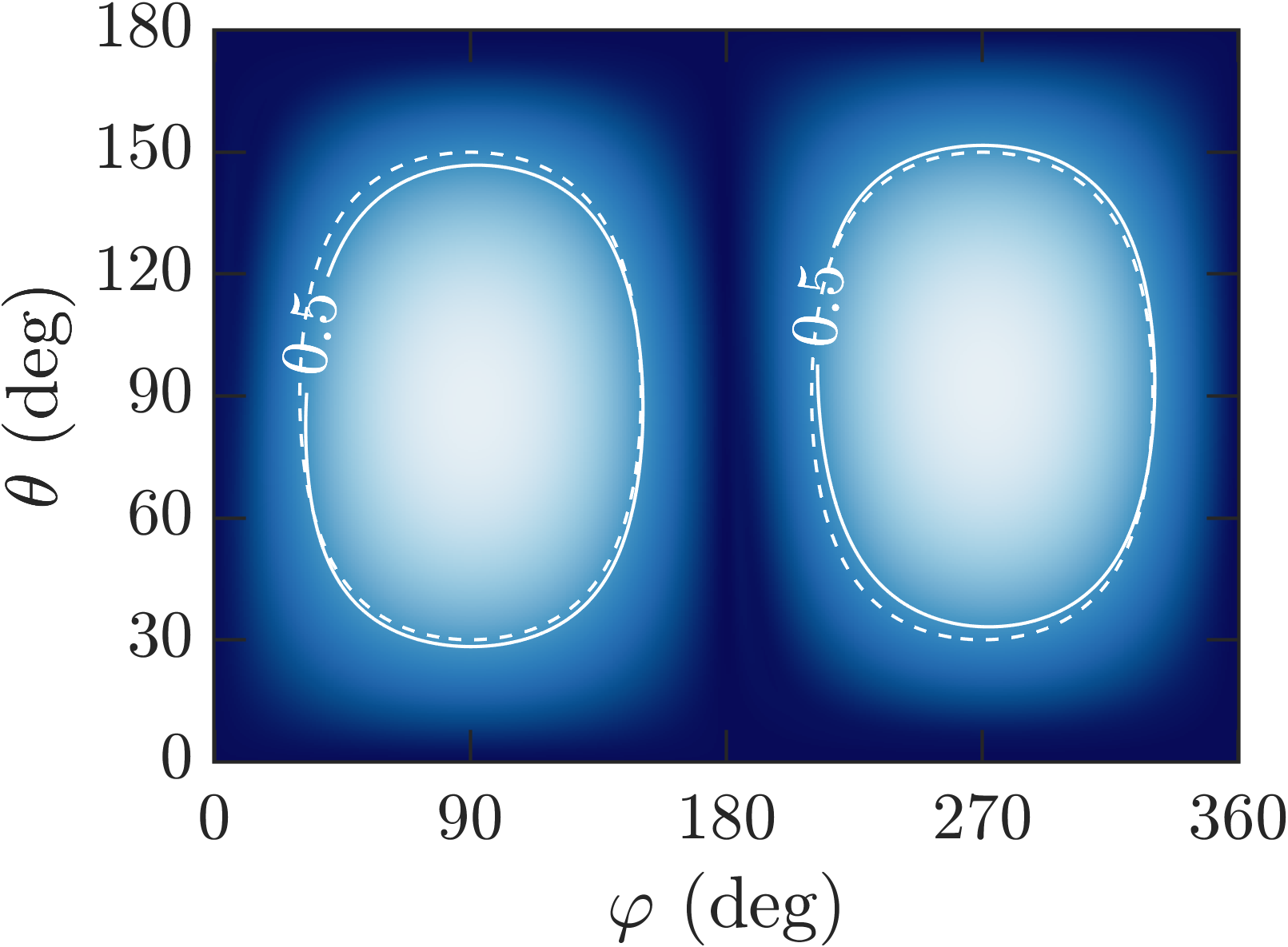}
        \label{fig:directionality_y}}
        \hfill
    \subfloat[]{ 
         \includegraphics[width=0.28\linewidth]{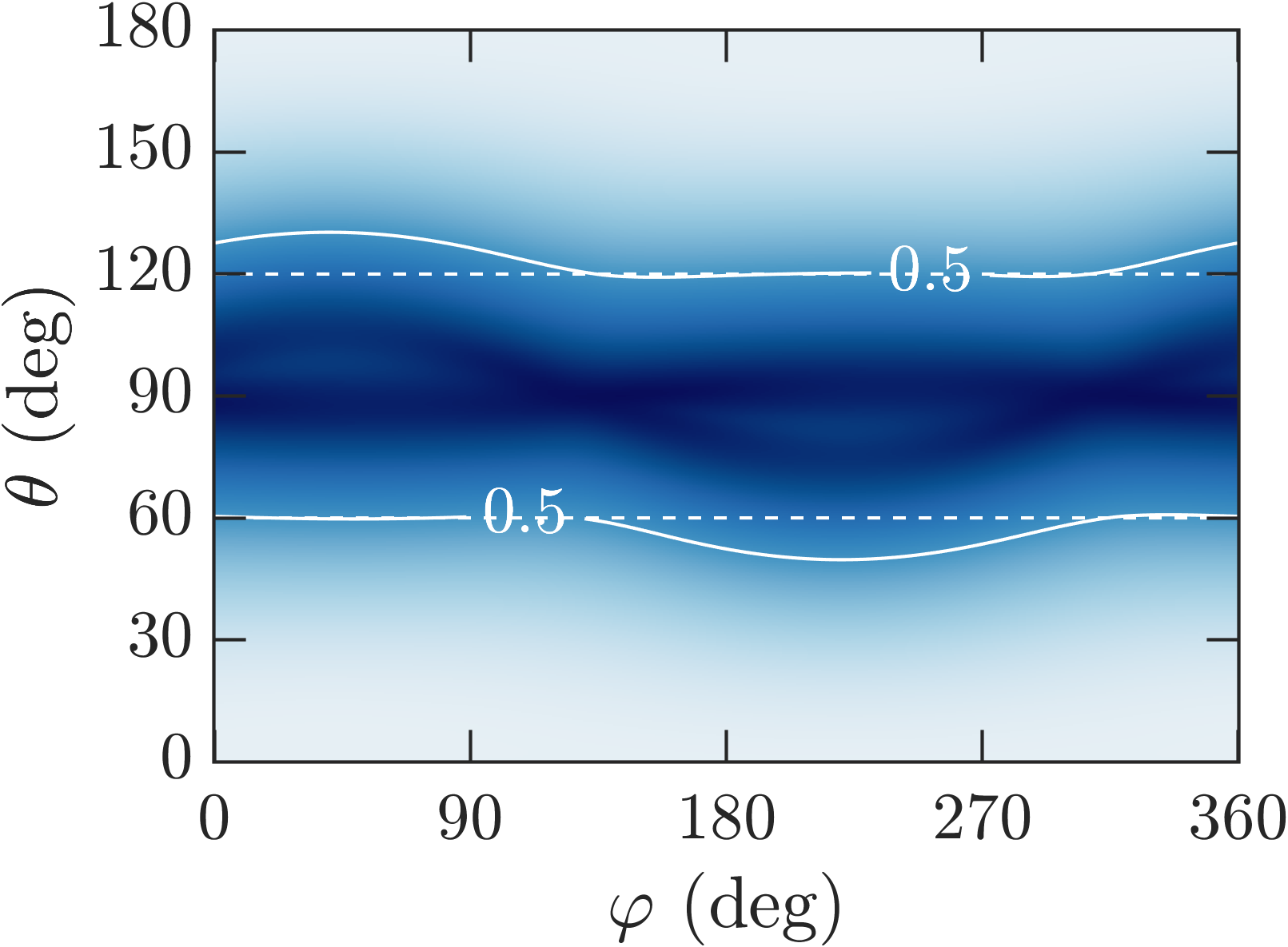}
        \label{fig:directionality_z}}
\caption{Directional characteristics of the generated envelope fields for optimization along (a) $\dhat=\xhat$, (b) $\dhat=\yhat$, and (c) $\dhat=\zhat$. The solid contour indicates the obtained $\Ruhat=0.5$, while the dashed contour corresponds to the expected $\Ruhat=0.5$ boundary for an ideal envelope field fully aligned with the optimization direction.} 
\label{fig:directionality} 
\end{figure*}

To further characterize the directional properties of the generated envelope fields, the parallel envelope alignment ratio $\Ruhat(\uhat(\theta,\varphi))$ defined in Eq.~(\ref{eq:Ruhat}) was evaluated for arbitrary observation directions $\uhat(\theta,\varphi)$. The resulting directional characteristics for the three optimization directions are shown in Fig.~\ref{fig:directionality}.

For each optimized solution, $R_\parallel(\uhat)$ attains its maximum in the vicinity of the corresponding optimization direction. As the observation direction deviates from the prescribed direction $\dhat$, the value of $R_\parallel(\uhat)$ decreases, indicating a reduced fraction of the envelope field aligned with the observation direction. For optimization along $\xhat$, $\yhat$, and $\zhat$, respectively, the highest values of $R_\parallel(\uhat)$ are observed around the corresponding target directions, demonstrating directional alignment of the generated envelope fields for all three optimization cases.

\subsection{Array Element Properties}
\begin{figure}[t!]
    \centering
        \small{(a)} 
        \includegraphics[width=0.28\linewidth]{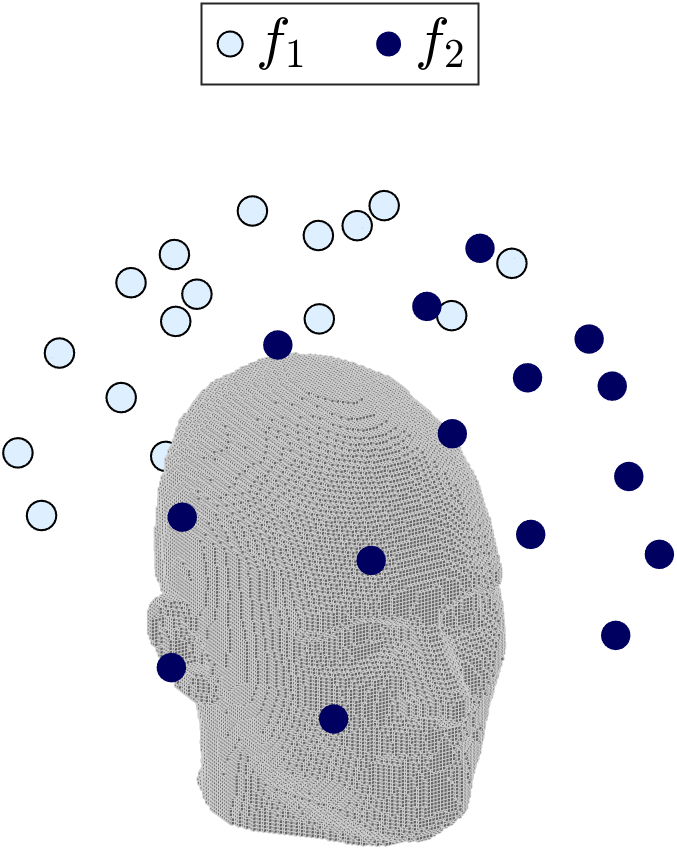}
        \hfill
        \includegraphics[width=0.28\linewidth]{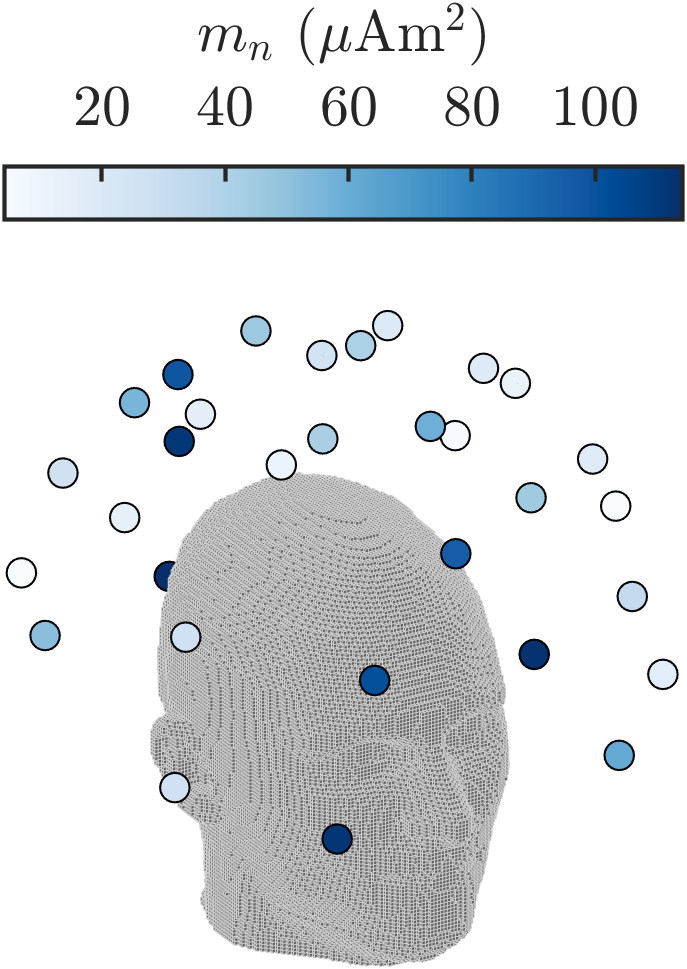} 
        \hfill
        \includegraphics[width=0.28\linewidth]{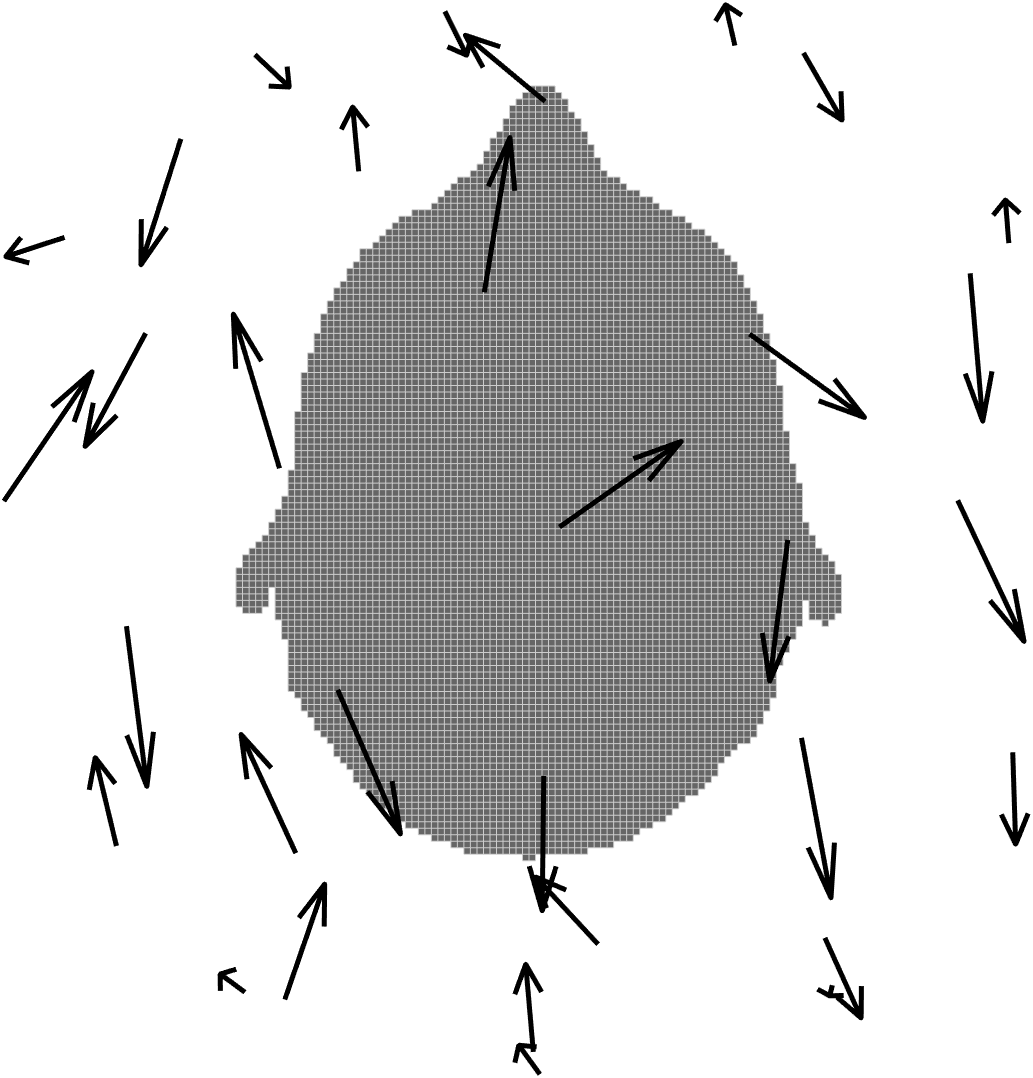} 
        \\\vspace{15pt}
        \small{(b)}
        \includegraphics[width=0.28\linewidth]{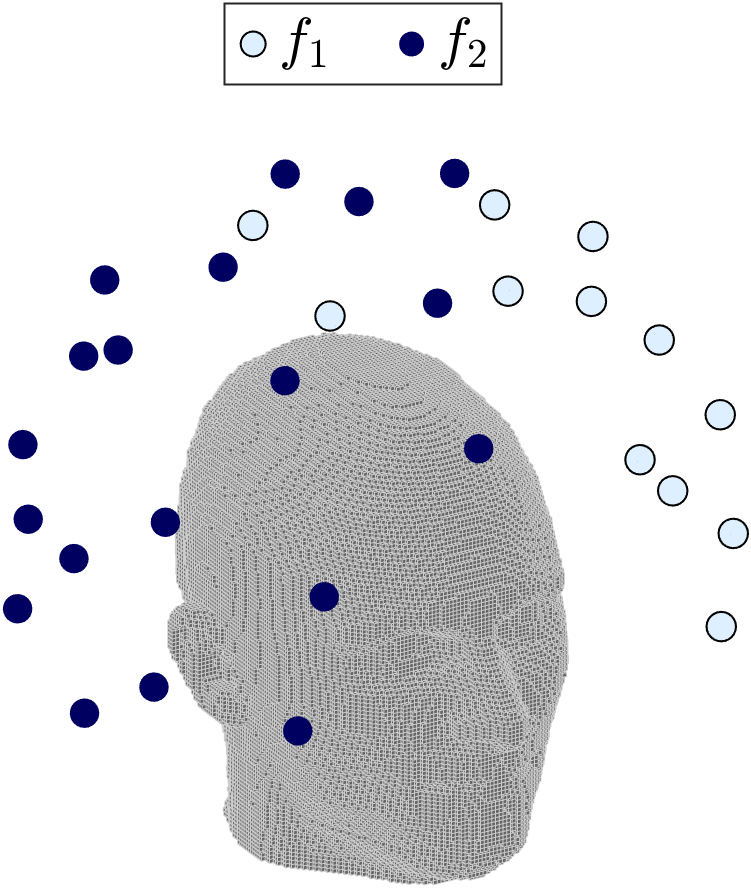}
        \hfill
        \includegraphics[width=0.28\linewidth]{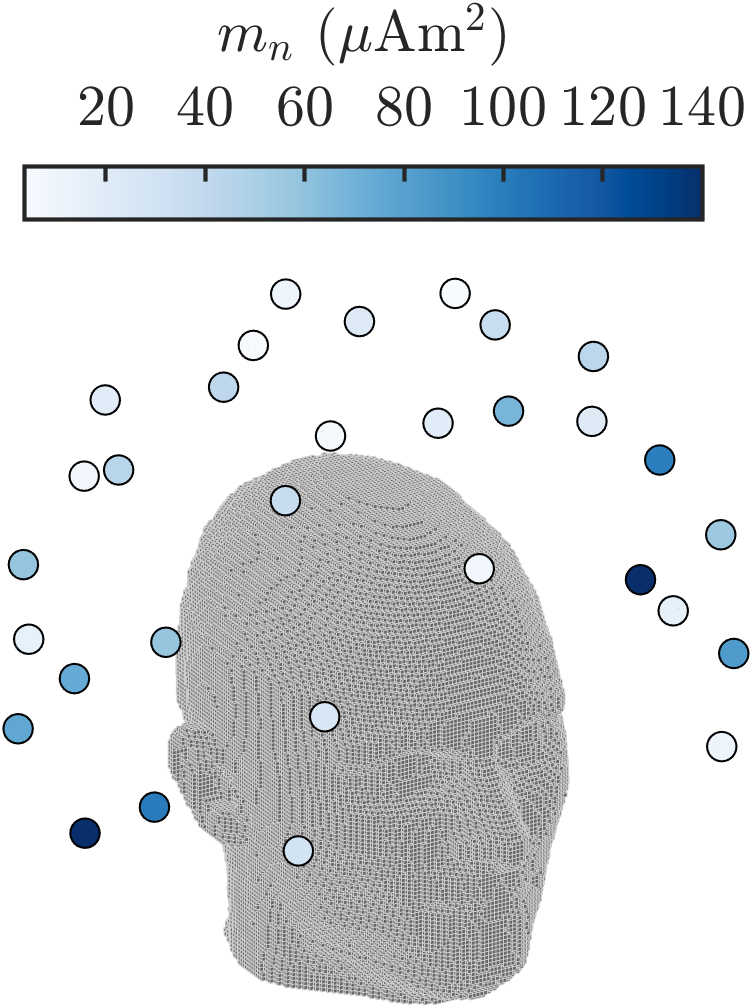} 
        \hfill
        \includegraphics[width=0.28\linewidth]{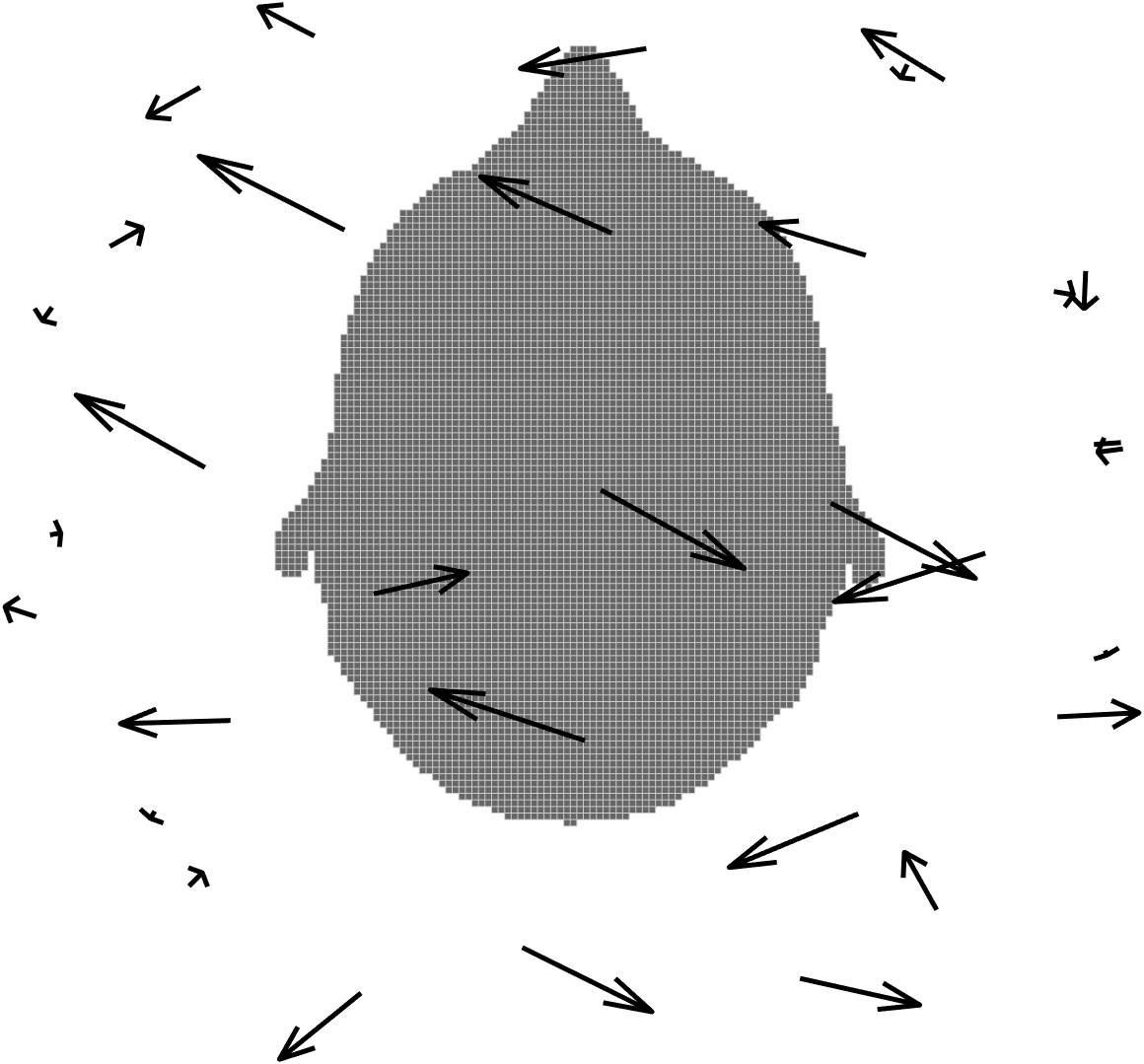} 
        \\\vspace{15pt}
        \small{(c)}
        \includegraphics[width=0.28\linewidth]{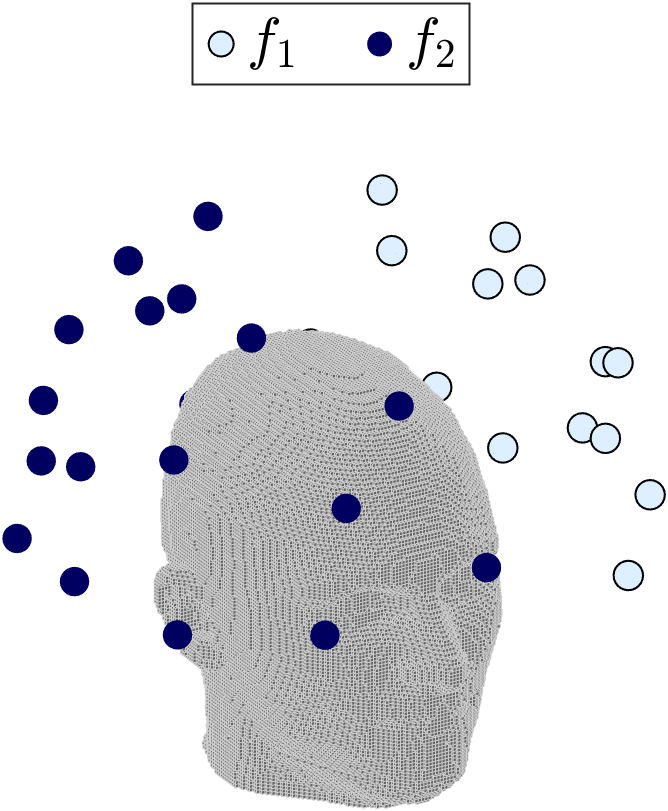}
        \hfill
        \includegraphics[width=0.28\linewidth]{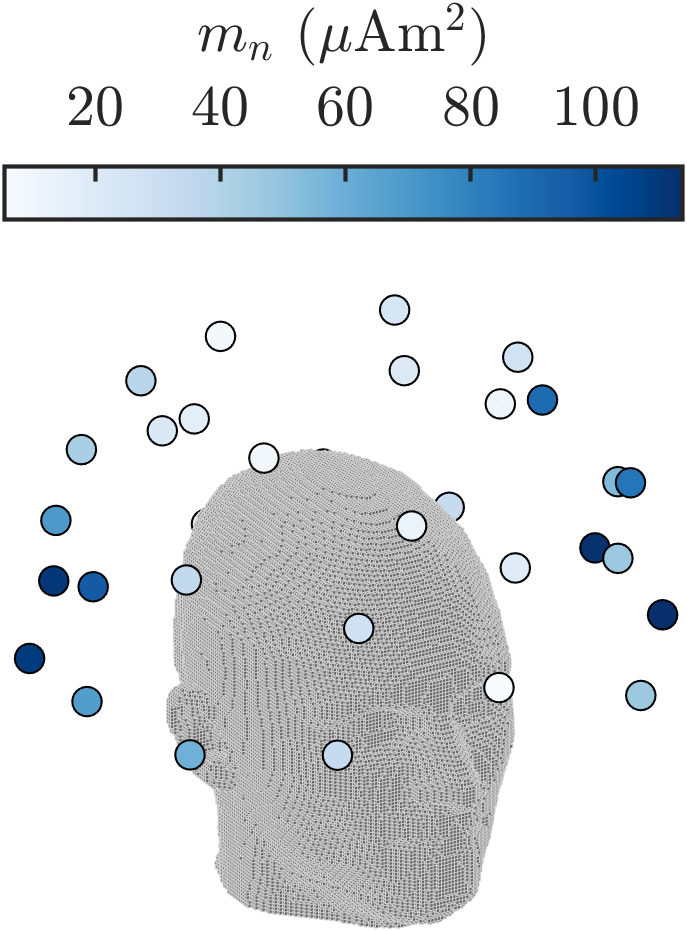} 
        \hfill
        \includegraphics[width=0.28\linewidth]{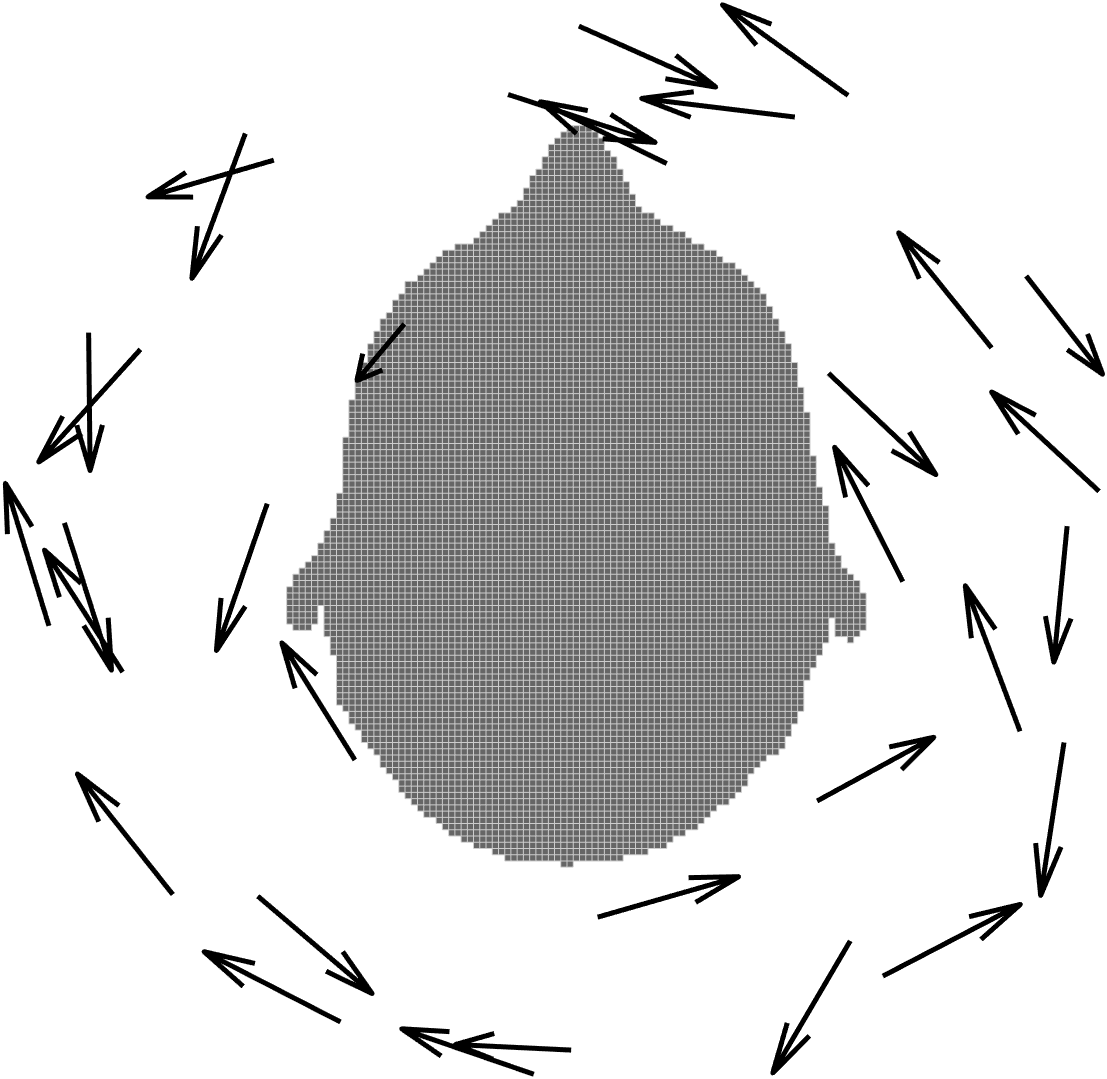} 
    \caption{Optimized array characteristics for orientation-selective TI stimulation. Rows correspond to optimization along (a) $\dhat=\xhat$, (b) $\dhat=\yhat$, and (c) $\dhat=\zhat$. The columns show the frequency assignment of each element ($f_1$ or $f_2$), the optimized magnetic dipole moment magnitudes, and the corresponding dipole-moment orientations. 
    }
    \label{fig:antenna}
\end{figure}

The optimized array configurations for the three target directions $\dhat\in\{\xhat,\yhat,\zhat\}$ are shown in Fig.~\ref{fig:antenna}. The figure presents the element frequency assignments, excitation magnitudes, and magnetic dipole-moment orientations resulting from the optimization method. Unique array configurations are obtained for all three optimization directions. The $\xhat$-optimized array, shown in Fig.~\ref{fig:antenna}(a), is characterized by an anterior-posterior frequency split, with the strongest excitations concentrated among elements in these regions. In contrast, the $\yhat$- and $\zhat$-optimized configurations, shown in Figs.~\ref{fig:antenna}(b) and \ref{fig:antenna}(c), respectively, primarily separate the two excitation frequencies between the lateral sides of the head, with the largest excitation magnitudes also occurring among these elements. The optimized magnetic dipole-moment orientations differ between all three cases, reflecting the distinct directional field requirements associated with each target orientation.

\subsection{Orientation-Selective Evaluation of the Scalar Framework}
\label{sec:results_TAP}
To evaluate the effect of the proposed orientation-selective optimization, the scalar TI framework of \cite{Soderstrom2026} was applied at the same operating frequency and numerical setup used in the present study. The resulting solution was then evaluated for the three directions $\dhat\in\{\xhat,\yhat,\zhat\}$ using the orientation-selective metrics introduced in Section \ref{sec:method_metrics}.

\begin{figure}[!bt]
    \centering
    \includegraphics[width=0.6\linewidth]{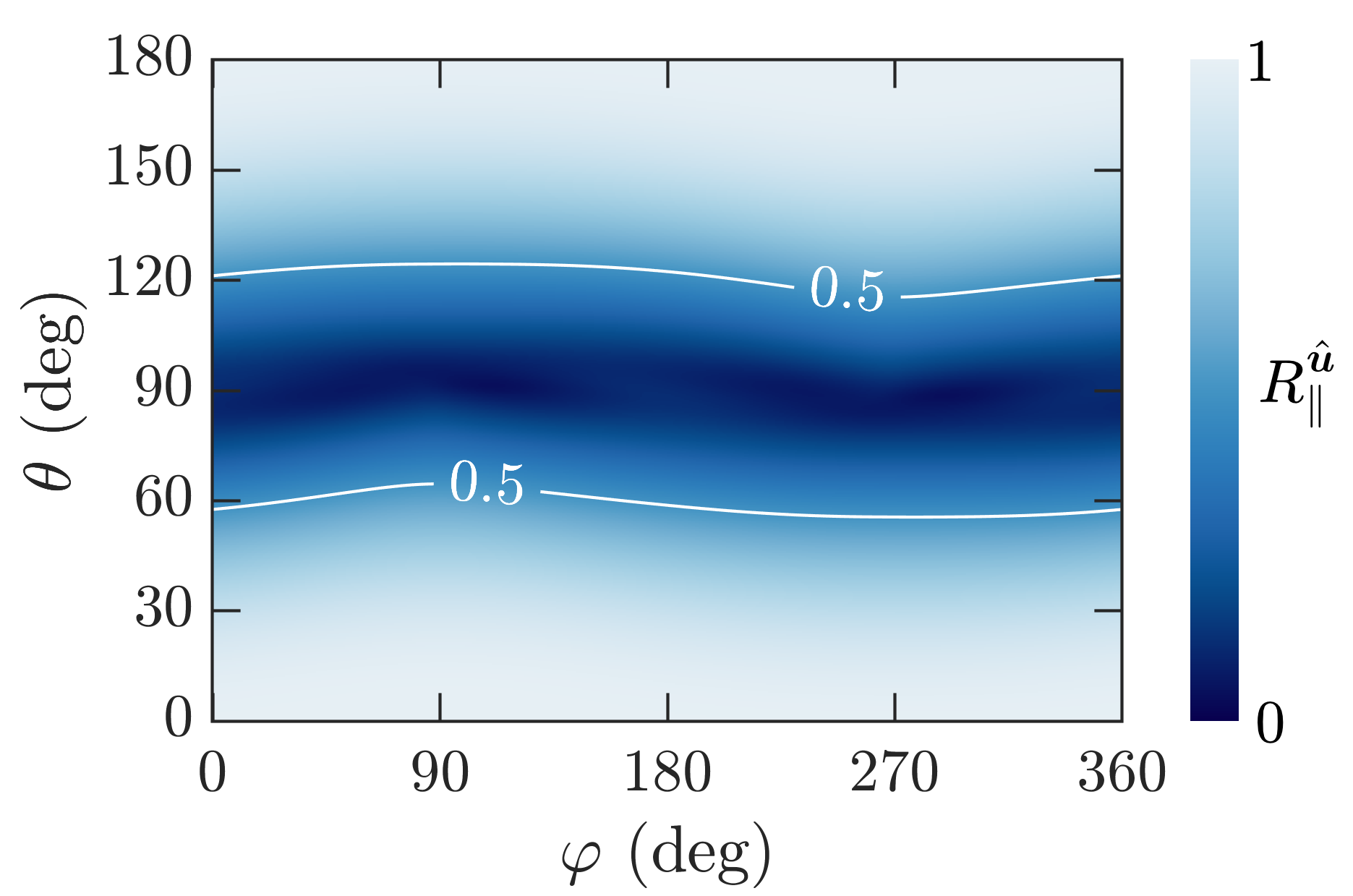}
    \caption{Directional characteristics of the scalar TI framework from \cite{Soderstrom2026}, evaluated using the envelope field alignment ratio $\Ruhat$ for different observation directions $\uhat(\theta,\varphi)$. The solid contour indicates when $\Ruhat=0.5$. 
    }
    \label{fig:directionality_TAP}
\end{figure}

The resulting performance metrics are summarized in Table~\ref{tab:TAP}. Since the underlying optimized array is identical in all cases, the total envelope intensity $I_{\mathrm{tot}}$ and focality $F$ remain unchanged. In contrast, the orientation-dependent quantities $R_{\parallel}^{\dhat}$, $I_\parallel$, and $I_\perp$ vary substantially with the evaluation direction. Among the three investigated directions, the largest alignment ratio and parallel envelope intensity are obtained for $\dhat=\zhat$, whereas considerably lower values are obtained for $\dhat=\xhat$ and $\dhat=\yhat$. The corresponding directional characteristics are shown in Fig.~\ref{fig:directionality_TAP}. The highest values of $\Ruhat$ occur around $\theta=0\si{\degree}$ and $\theta=180\si{\degree}$, indicating a dominant envelope orientation along the head-centered $\zhat$-axis.

\begin{table}[b!]
    \renewcommand{\arraystretch}{\tablestretch}
    \caption{Orientation-selective performance metrics evaluated for the scalar TI framework of \cite{Soderstrom2026}. The same optimized array is analyzed for the three directions $\dhat\in\{\xhat,\yhat,\zhat\}$ using the metrics introduced in Section \ref{sec:method_metrics}.}
    \label{tab:TAP}
    \centering
    \begin{tabular}{|c|c|c|c|c|c|c|}
    \hline
     Direction & \multicolumn{1}{c|}{Ratio} & \multicolumn{3}{c|}{Intensity (V/m)} & Focality (cm)
     \\
     \multicolumn{1}{|c|}{$\dhat$} & \multicolumn{1}{c|}{$R_{\parallel}^{\dhat}$} &  \multicolumn{1}{c}{$\Ipar$} & \multicolumn{1}{c}{$\Iperp$} & \multicolumn{1}{c|}{$\Itot$} & \multicolumn{1}{c|}{$F$}
     \\\hline\hline
     $\xhat$ & 0.113 & 25.0 & 87.1 &  88.0 & 3.56 
     \\
     $\yhat$ & 0.081 & 15.6 & 87.6 & 88.0 & 3.56 
     \\
     $\zhat$ & 0.986  & 86.5 & 25.7 & 88.0 & 3.56 
     \\\hline
    \end{tabular}
\end{table}

\section{Discussion}

\subsection{Orientation-Selective Envelope Generation}
The results demonstrate that the proposed framework is capable of generating envelope fields with a prescribed dominant orientation while maintaining deep brain focusing. For all investigated target directions, the generated envelope fields were dominated by the component parallel to the desired direction. This is evident from the field distributions in Fig.~\ref{fig:field_distribution}, where the parallel envelope component consistently forms a spatially localized focus at the target location. Furthermore, the total and parallel envelope fields exhibit highly similar spatial distributions, indicating that the total envelope field is largely dominated by the desired directional component. In contrast, the perpendicular envelope component remains weak throughout the head model and does not produce a distinct focal region. This observation is further supported by the high envelope alignment ratios $\Rdhat$ reported in Table~\ref{tab:base}, as well as the close agreement between the obtained and ideal directional characteristics of $\Ruhat$ in Fig.~\ref{fig:directionality}. 

The directional characteristics in Fig.~\ref{fig:directionality} provide information that cannot be inferred from the scalar envelope alone. While $\Rdhat$ quantifies alignment along a single prescribed direction, $\Ruhat$ reveals the full angular behavior of the generated envelope field. It should be noted that the angular extent of the regions with high $\Ruhat$ is not a measure of imperfect orientation selectivity. Even for a field perfectly aligned with $\dhat$, the projected field remains non-zero for observation directions deviating from $\dhat$. Consequently, the relevant comparison in Fig. \ref{fig:directionality} is not the spread of the contour itself, but rather the agreement between the optimized (solid lines) and ideal (dashed lines) directional characteristics. The close correspondence between the obtained and ideal contours indicates that the optimized envelope fields behave similarly to fields possessing a dominant orientation along the prescribed direction.

\subsection{Spatial and Orientation-Selective Focality}
Orientation selectivity was achieved while preserving spatial confinement. As shown in Table~\ref{tab:base}, the focality values remain comparable across all investigated target directions and are similar to that obtained using the scalar envelope optimization framework in Table~\ref{tab:TAP}. This suggests that the additional orientation-selective constraint does not fundamentally prevent the generation of highly localized envelope fields for the investigated array configurations.

The maximum perpendicular envelope intensity $\Iperp$ remained below half of the peak total envelope intensity, $\Iperp < 0.5\Itot$, for all optimized cases, see Table \ref{tab:base}. Thus, the perpendicular envelope component never entered the high-intensity region used to characterize the spatial focality, Eqs. \eqref{eq:focality_volume} and \eqref{eq:focality}, even for coordinates inside of the defined focality volume $\Vfoc$. This observation highlights the additional dimension of selectivity provided by the proposed framework. Although the total envelope field exhibits a spatially localized focus, the dominant modulation within this region remains strongly aligned with the prescribed direction $\dhat$. Consequently, locations experiencing high total envelope magnitudes are simultaneously characterized by a preferred field orientation. In contrast, directions orthogonal to $\dhat$ remain at intensity levels comparable to those found outside the spatial focal region $\Vfoc$. The obtained focus can therefore be viewed as exhibiting not only spatial focality, but also orientational focality.

\subsection{Implications of the Orientation-Selective Framework}
The results obtained using the scalar framework, presented in Section \ref{sec:results_TAP}, provide additional insight into the role of orientation-selective optimization and evaluation. When the scalar TI framework of \cite{Soderstrom2026} was evaluated using the orientation-selective metrics introduced in this work, the resulting envelope field was found to be strongly aligned with the $\zhat$ direction. This is evident from the values reported in Table \ref{tab:TAP} and directional characteristics shown in Fig.~\ref{fig:directionality_TAP}, which most closely resemble what was obtained for the $\zhat$-optimized solution in Fig.~\ref{fig:directionality}. 

Although the scalar optimization framework is capable of generating a spatially focused envelope field, it provides no means of quantifying or controlling the dominant envelope orientation. The orientation-selective metrics introduced in this work reveal that a preferred envelope orientation may emerge even when orientation is not considered during scalar optimization. While the scalar framework is limited to controlling the spatial distribution of the envelope magnitude, the proposed framework additionally enables the dominant envelope orientation to be both controlled and quantified.

A comparison of the optimized array configurations further suggests that the dominant $\zhat$ orientation observed for the scalar framework originates from the underlying carrier fields established during the first optimization stage. In particular, the magnetic dipole-moment orientations reported in \cite{Soderstrom2026} are qualitatively similar to those obtained for the $\zhat$-optimized configuration shown in Fig.~\ref{fig:antenna}(c). Since the placement and orientations of the array elements are determined during the TR stage, this stage largely defines the directional characteristics of the generated carrier fields. 

This observation highlights the complementary roles of the two optimization stages. The TR stage determines the directional characteristics of the underlying carrier fields, whereas the TI stage determines how these carrier fields combine into an envelope. Consequently, control of the final envelope orientation cannot be achieved through the TI objective alone, since the achievable envelope orientation remains fundamentally constrained by the carrier-field orientations established during the TR stage.

\subsection{Influence of Array Geometry}
The optimized array configurations shown in Fig.~\ref{fig:antenna} demonstrate that different target orientations are realized through different combinations of frequency assignments, excitation amplitudes, and magnetic dipole-moment orientations. Similar to the scalar optimization framework in \cite{Soderstrom2026}, the resulting solutions exploit the underlying TI mechanism by separating the array into two groups associated with the carrier frequencies $f_1$ and $f_2$. A limited number of elements carry the dominant excitation amplitudes, while the remaining elements provide additional degrees of freedom for shaping the envelope field and suppressing unwanted modulation.

The frequency assignments and excitation distributions are strongly dependent on the prescribed direction $\dhat$. In particular, the $\xhat$-optimized solution exhibits a predominantly anterior-posterior separation of the carrier frequencies, whereas the $\yhat$- and $\zhat$-optimized solutions primarily separate the frequencies between the lateral sides of the head. This demonstrates that the optimization utilizes different parts of the available antennas to generate the desired envelope orientation.

The most noticeable differences between the optimized arrays are observed in the orientations of the magnetic dipole moments. These orientations are established during the TR stage, where the array elements are matched to the local polarization of the time-reversed field at the candidate antenna locations. As a result, different target directions lead to different array configurations and field-generation strategies.

The $\xhat$-optimized solution differs somewhat from the $\yhat$- and $\zhat$-optimized solutions. As shown in Table~\ref{tab:base}, both the envelope-alignment ratio $R_{\parallel}^{\dhat}$ and the peak parallel envelope intensity $I_\parallel$ are lower for $\xhat$, while the focality value $F$ is slightly higher. This suggests that the achievable degree of orientation selectivity is influenced not only by the optimization objective, but also by the geometry of the antenna array and the associated field-polarization characteristics.

These observations indicate that practical implementations of orientation-selective microwave TI may depend on both the optimization framework and the array design. Antenna array geometry and element polarization characteristics are therefore expected to play an important role in future realizations using physical antenna elements rather than idealized MPDs.

\subsection{Limitations and Future Work}
\subsubsection{Idealized Source Model} 
The present study employs magnetic point dipoles as idealized source elements in order to isolate the field-shaping capabilities of the proposed framework from antenna design considerations. Practical antenna implementations are expected to introduce additional constraints, including mutual coupling and other antenna-dependent effects, such as polarization characteristics, that are not captured by the present model. Furthermore, the achievable orientation-selective performance may depend on both the antenna geometry and the available candidate source locations. Future work should therefore investigate the proposed framework using physically realizable antenna arrays.

\subsubsection{Spatially Varying Orientation Fields} 
A single desired direction $\dhat$ was considered throughout the head model in the present work. While suitable for demonstrating the proposed orientation-selective framework, neural pathways generally exhibit spatially varying orientations. Future studies could therefore incorporate orientation maps obtained from white
matter tracts \cite{Nordin2019}. This would allow the desired direction to vary spatially according to the underlying neuronal anatomy.

\subsubsection{Neuronal Activation Models}
The proposed framework was evaluated as an electromagnetic field-shaping problem and does not directly model neural activation. The optimization objective was formulated to maximize envelope alignment and spatial confinement rather than a specific neurophysiological response. While field orientation was controlled explicitly, the relationship between orientation-selective envelope fields and neural activation remains to be established. Future work should therefore investigate the proposed field distributions using biophysical neuron models and anatomically relevant target structures. 

\subsubsection{Safety Evaluation}
Compliance with the IEEE SAR guideline was used as a standardized electromagnetic exposure reference and to provide a common basis for comparing different optimization strategies. However, SAR compliance alone does not establish clinical safety or stimulation efficacy. Translation of a microwave TI neuromodulation system toward practical applications would require additional investigations, including thermal modeling, analyses of exposure duration, patient-specific evaluation, and neuromodulation-specific safety considerations.

\section{Conclusion}
This work presents an extension of microwave temporal interference beyond conventional spatial envelope shaping to joint spatial and orientational shaping for noninvasive deep brain stimulation.  Conventional temporal interference optimization relies on scalar envelope formulations that characterize only the envelope magnitude, despite the well-established dependence of neuronal activation on field orientation. The proposed framework introduces orientation-selective envelope formulations and a corresponding two-stage optimization framework. The orientation-informed TR stage provides directional control during carrier-field generation, while the orientation-selective TI stage promotes envelope formation along a prescribed direction. Together, these stages enable simultaneous spatial and orientational selectivity of the generated envelope fields.
Numerical simulations in a realistic anatomical head model demonstrated that envelope fields can be aligned with prescribed target directions while maintaining focality comparable to, or better than, that obtained using conventional scalar envelope optimization. The results further revealed that dominant envelope orientations may emerge even when orientation is not explicitly considered during optimization, and the proposed method enables this field property to be both quantified and controlled. The proposed framework thus extends microwave temporal interference beyond conventional spatial envelope shaping to joint spatial and orientational shaping, making envelope orientation both a quantifiable field characteristic and an explicit optimization objective. This provides an additional degree of freedom for future neuromodulation applications.
Future work should investigate the relationship between the resulting orientation-selective field distributions and neural activation using anatomically informed axonal orientations, biophysical neuron models, and experimentally realizable antenna arrays.

\section*{Acknowledgment}
The work of M. S. and M. D. was supported by the Swedish Research Council, project number 2023-04887.

\bibliography{sources}
\bibliographystyle{IEEEtran}

\end{document}